\pdfoutput=1
\documentclass[sigconf, nonacm]{acmart}
\usepackage{textcase}
\makeatletter
\expandafter\def\expandafter\@secfont\expandafter{\@secfont\MakeTextUppercase}
\makeatother

\usepackage{tabularx,multirow,tikz,xurl,fontawesome5,algorithm,algpseudocode}
\usetikzlibrary{arrows.meta,positioning,fit,calc,shapes.geometric}
\newcommand{\op}[1]{\textsc{#1}}
\newcommand{\code}[1]{\texttt{#1}}

\newcommand{\ragref}{zhang2026ragstack}
\usepackage{colortbl}
\usepackage{subcaption}
\usepackage{placeins}
\usepackage{cuted}
\definecolor{figstepblue}{HTML}{1F4E9C}
\DeclareRobustCommand{\figstep}[1]{\tikz[baseline=(fsn.base)]\node[circle,fill=black,text=white,inner sep=.5pt,minimum size=1.15em,font=\footnotesize\bfseries](fsn){#1};}
\DeclareRobustCommand{\figstepblue}[1]{\tikz[baseline=(fsn.base)]\node[circle,fill=figstepblue,text=white,inner sep=.5pt,minimum size=1.15em,font=\footnotesize\bfseries](fsn){#1};}
\usepackage[normalem]{ulem}
\AtBeginDocument{\emergencystretch=1.5em}
\makeatletter
\g@addto@macro\normalsize{%
  \setlength\abovedisplayskip{4.0pt plus 1.0pt minus 1.5pt}%
  \setlength\belowdisplayskip{4.0pt plus 1.0pt minus 1.5pt}%
  \setlength\abovedisplayshortskip{2.5pt plus 1.0pt minus 1.0pt}%
  \setlength\belowdisplayshortskip{2.5pt plus 1.0pt minus 1.0pt}%
}
\makeatother
\makeatletter
\renewcommand\fs@ruled{\def\@fs@cfont{\bfseries}\let\@fs@capt\floatc@ruled
  \def\@fs@pre{{\color{black}\hrule height.8pt depth0pt}\kern1.5pt}%
  \def\@fs@post{\kern1.5pt{\color{black}\hrule}\kern-1.5pt\relax}%
  \def\@fs@mid{\kern1.5pt{\color{black}\hrule}\kern1.5pt}%
  \let\@fs@iftopcapt\iftrue}
\let\coat@orig@typeset@author@bx\@typeset@author@bx
\def\@typeset@author@bx{\bgroup
  \let\coat@orig@href\href
  \def\href##1##2{\leavevmode\hbox to\hsize{\hss\coat@orig@href{##1}{##2}\hss}}%
  \coat@orig@typeset@author@bx
\egroup}
\makeatother
\begin{document}
\title[COAT: Co-Optimizing Agent Trajectory Retrieval]{COAT: \texorpdfstring{\underline{C}}{C}o-\texorpdfstring{\underline{O}}{O}ptimizing \texorpdfstring{\underline{A}}{A}gent \texorpdfstring{\underline{T}}{T}rajectory Retrieval}
\author{Haikai Zhao}
\affiliation{%
  \institution{Simon Fraser University}
  \city{Burnaby}
  \country{Canada}
}
\email{hza214@sfu.ca}

\author{Haisheng Fu}
\affiliation{%
  \institution{University of British Columbia}
  \city{Vancouver}
  \country{Canada}
}
\email{Haisheng.fu@ubc.ca}

\author{Zhen Zhang}
\affiliation{%
  \institution{Amazon Web Services}
  \city{Santa Clara}
  \country{USA}
}
\email{zhangzhen.dev@gmail.com}

\author{Zhengjie Miao}
\affiliation{%
  \institution{Simon Fraser University}
  \city{Burnaby}
  \country{Canada}
}
\email{zhengjie@sfu.ca}

\author{Zhenman Fang}
\affiliation{%
  \institution{University of Minnesota}
  \city{Twin Cities}
  \country{USA}
}
\email{zhenman@umn.edu}

\begin{abstract}

LLM agents retrieve past execution trajectories across vector, graph, and relational stores as episodic memory to guide multi-step reasoning and avoid repeating earlier mistakes on new agent tasks. Unlike relational query optimization, where equivalent plans return the same answer, changing the query plan structure or parameters of a trajectory retrieval plan alters the retrieved memory and changes agent task quality, token consumption, and latency. Optimizing these plans is challenging because evaluating candidates without an analytical cost model requires costly full-episode agent rollout, plan structures and operator parameters exhibit strong inter-dependencies across a large design space, and heterogeneous workloads favor different retrieval plans.

We present \textbf{COAT}, to our knowledge, the first multi-objective optimizer that jointly searches query plans and configurations for cross-storage agent trajectory retrieval. COAT embeds diverse query plans and configurations into a continuous latent space for joint exploration and discovers quality, token, and latency Pareto frontiers under limited budgets via design-space pruning and structure-space Gaussian processes.
At runtime, COAT reuses the exploration history with no extra profiling runs to select the optimal retrieval plan for each query.
Across three long-horizon agent benchmarks, COAT reaches $1.37\times$ to $5.09\times$ the quality of a no-memory agent.
It outperforms six experience-based memory baselines in mean quality with up to 64.2\% fewer tokens and 60.3\% lower latency.
Under the same evaluation budget, COAT discovers Pareto frontiers with up to 113.6\% higher normalized hypervolume than competing design-space search methods.\looseness=-1
\end{abstract}
\maketitle

\pagestyle{plain}
\begingroup\small\noindent\raggedright\textbf{Artifact Availability:}\\
The source code, data, and/or other artifacts have been made available at \url{https://github.com/DamonZhao-sfu/COAT}.
\endgroup

\section{Introduction}
\label{sec:problem-setting}

\begin{figure}[!tbp]
\centering
\includegraphics[width=\columnwidth]{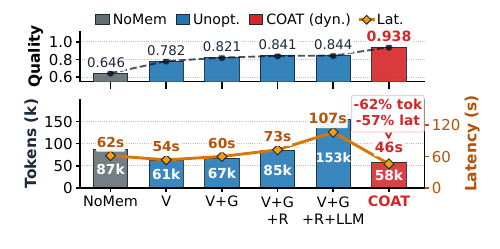}
\caption{Fixed retrieval plans vs.\ COAT on ScienceWorld. Vector retrieval \texttt{V} cuts tokens and latency by avoiding early trial-and-error steps. Untuned graph \texttt{G}, rerank \texttt{R}, and semantic \texttt{LLM} stages reverse those savings while quality stalls.}
\label{fig:intro-motivation}
\end{figure}
\begin{figure*}[!t]
\centering
\includegraphics[width=\textwidth]{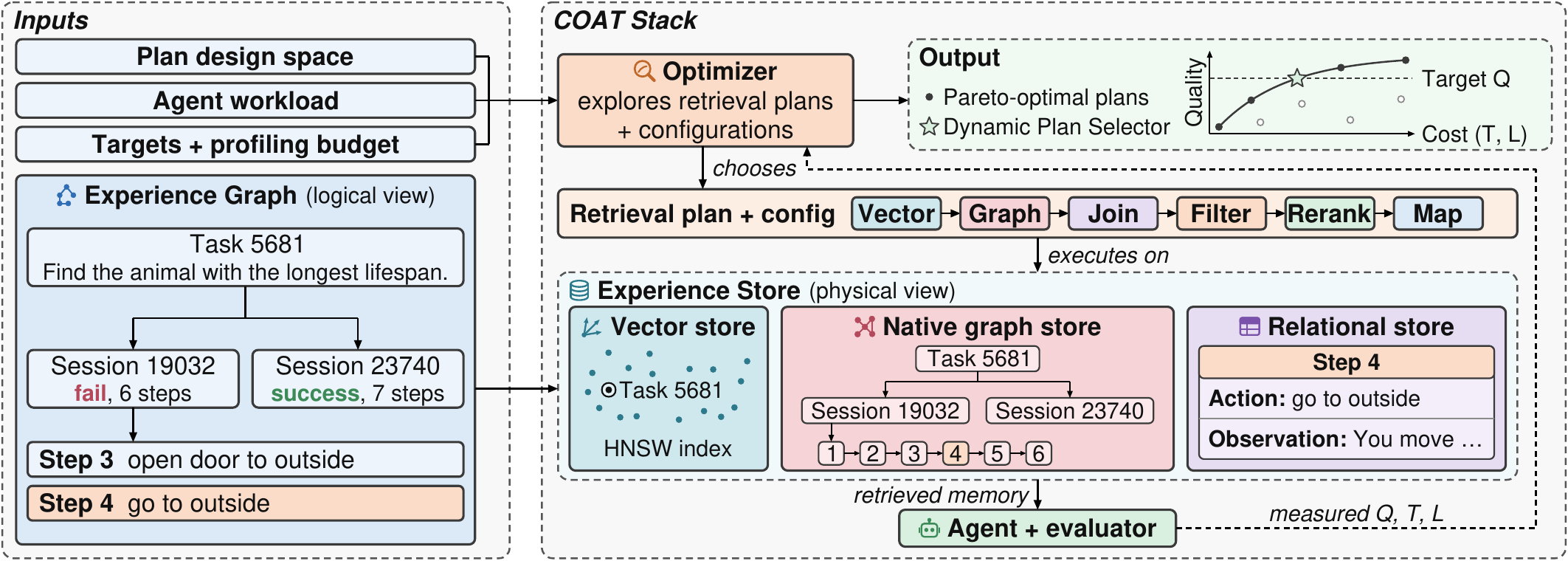}
\caption{\textbf{Logical experience graph and COAT stack.} Left: agent tasks branch into failed and successful sessions of ordered steps. Right: COAT jointly explores cross-storage plan structures and configurations over a unified vector--graph--relational store to output a Pareto frontier and {a dynamic plan selector calibrated to the user's workload quality target}.}
\label{fig:overview}
\label{fig:mapping}
\end{figure*}

LLM agents solving long-horizon interactive tasks such as ALFWorld~\cite{shridhar2021alfworld}, ScienceWorld~\cite{wang2022scienceworld}, and WebShop~\cite{yao2022webshop} retrieve past \emph{agent trajectories} as episodic memory on new tasks.
Each trajectory contains ordered steps, semantic text, and execution links between steps~\cite{zheng2026trajectorydb}. Recent systems therefore store experience across vector, graph and relational engines~\cite{zheng2026trajectorydb,liao2026expgraphs,bae2026akasicmem}. A retrieval plan combines operators from these engines. Vector search finds similar past tasks or steps~\cite{zhao2024expel,fang2025memp}. Relational operators filter on task status and metadata and join tasks to their sessions~\cite{zheng2026trajectorydb,liao2026expgraphs}.
Graph traversal follows links from the retrieved entries to related steps~\cite{xu2025amem,jin2026exg}, and rerankers reorder the candidates ~\cite{feng2026expharness,zhang2025gmemory}. Semantic operators call an LLM to split a task into subgoals or to summarize trajectories at higher inference cost~\cite{patel2024lotus,zheng2026trajectorydb}. 

Equivalent rewrites of a relational query preserve its answer~\cite{selinger1979access,graefe1995cascades}.
Trajectory retrieval works differently because changing either the query plan or its configuration alters the memory injected into the agent~\cite{patel2024lotus,russo2025abacus}.
At each step, the agent rereads the injected memory alongside its interaction history.
Yet relevant trajectories can guide better actions and help the agent finish a multi-step task in fewer steps.
Query plans and configurations therefore jointly determine task quality, token use, and latency over the entire episode.\looseness=-1

Figure~\ref{fig:intro-motivation} shows how different retrieval plans affect quality, tokens, and latency on ScienceWorld.
Adding vector retrieval (\texttt{V}) raises quality from 0.646 to 0.782 and cuts tokens from 87.2k to 61.2k and latency from 61.9\,s to 53.8\,s, as relevant trajectories help agents avoid early trial-and-error steps despite longer prompts.
Extending vector retrieval with graph traversal (\texttt{G}) to discover related trajectories and reranking (\texttt{R}) to prioritize relevant ones further improves quality, but also introduces more cost. The resulting \texttt{V+G+R} plan reaches 0.841 quality at 85.4k tokens and 73.0\,s latency.
Adding an untuned LLM stage barely improves quality to 0.844 while pushing tokens to 153.3k and latency to 106.6\,s, as noisy retrieved trajectories can mislead agents into unnecessary actions and retries~\cite{liao2026expgraphs,zhang2026faultymem}. More operators do not always help. It matters which operators are used, how they are configured, and for which tasks. COAT jointly optimizes query plan structures and configurations and dynamically selects a plan for each task, achieving 0.938 quality with 57\% lower latency than the untuned \texttt{V+G+R+LLM} plan. Realizing these gains poses three challenges for retrieval plan optimization:

(1)~\textbf{Expensive end-to-end black-box evaluation.} Retrieval cost alone cannot predict downstream outcomes, so there is no analytical cost model. Scoring each retrieval plan requires full multi-step agent episodes with repeated LLM calls and environment steps, so only a few dozen plans can be evaluated under limited budget~\cite{hua2026agentopt,\ragref,li2026ragperf,liang2025athena}.

(2)~\textbf{Vast coupled plan--configuration design space.} Valid cross-storage query plan structures and configurations form a vast coupled space where plan structure determines which parameters apply and how they alter retrieved memory. Across our benchmarks, 46.4\% of parameter changes reverse their quality effect across plans, requiring joint search rather than staged tuning in discrete space.

(3)~\textbf{Query-level memory heterogeneity.} Queries within one workload vary sharply in horizon and failure modes~\cite{wen2026memotype,zhao2026omce}, so one static retrieval plan~\cite{conway2025syftr,\ragref,strand2026agenticautorag} sacrifices quality on hard tasks or efficiency on easy ones.

We present \textbf{COAT}, a multi-objective optimizer for agent trajectory retrieval over vector, graph, and relational stores (Section~\ref{sec:system}).
Unlike fixed-template or static RAG optimizers~\cite{zhang2026ragstack,conway2025syftr}, COAT jointly searches diverse cross-storage query plan topologies and configurations and adapts per task dynamically.
On ALFWorld, ScienceWorld, and WebShop, COAT has higher mean quality and lower mean token use and latency than six agent memory systems. With the same evaluation budget, its normalized hypervolume is 9.4\%--113.6\% higher than competing search baselines across benchmarks. Our contributions are:

\begin{list}{\textbullet}{\setlength{\leftmargin}{1.05em}\setlength{\labelwidth}{0.6em}\setlength{\labelsep}{0.35em}\setlength{\topsep}{1pt}\setlength{\partopsep}{0pt}\setlength{\itemsep}{0.5pt}\setlength{\parsep}{0pt}}
  \item \textbf{Joint plan--configuration representation (Section~\ref{sec:representation}).} We embed variable query plan trees and configurations into a continuous space for joint optimization{\ via a learned grammar-constrained variational autoencoder (VAE) that decodes every latent vector into a valid plan}.\looseness=-1\par
  \item \textbf{Multi-objective plan exploration (Section~\ref{sec:trace}).} We combine diverse candidate generation, structure-space Gaussian processes, and design-space pruning to discover Pareto frontiers under tight budgets.\looseness=-1\par
  \item \textbf{Query-level runtime memory adaptation (Section~\ref{sec:trace-routing}).} Reusing exploration records without extra LLM calls, COAT predicts per-query utility to adapt retrieval plans across queries under a user-defined target quality.\looseness=-1\par
\end{list}
\section{Background \& Motivation}
\label{sec:existing-approaches}
\label{sec:design-contrasts}

\subsection{Agent Trajectory as Experience Graph}
\label{sec:experience-graph-difference}
LLM agents record multi-step interactions as persistent trajectories of tasks, branching failed and successful sessions, and ordered execution steps~\cite{zheng2026trajectorydb}.
Following Trellis~\cite{liao2026expgraphs}, we organize these trajectories with their outcomes and transitions into a queryable logical \emph{experience graph} (Figure~\ref{fig:overview}, left).
This graph combines hierarchical steps, rich textual content requiring semantic reasoning, and execution lineage linking events, states, and artifacts~\cite{zheng2026trajectorydb}.
To support efficient retrieval over such heterogeneous data, recent systems combine vector, graph, and relational storage engines~\cite{zheng2026trajectorydb,liao2026expgraphs,bae2026akasicmem}.
For example, Trellis pairs vector search with relational links and graph traversal~\cite{liao2026expgraphs}, while TrajectoryDB combines traversal and sequence matching with relational and LLM predicates~\cite{zheng2026trajectorydb}. We store the experience graph in a single database instance that integrates vector, graph, and relational storage engines (Figure~\ref{fig:overview}, bottom right).
A vector index supports semantic search over task and step embeddings, a native graph store tracks task--session hierarchies and execution lineage, and a relational store supports joins and filters over actions, observations, outcomes, and metadata.
Operators from all three engines can be composed into a unified execution plan, exposing cross-engine dependencies and enabling COAT to jointly optimize operator selection, ordering, and configurations.

COAT retains raw trajectories as immutable first-class records in the experience graph. Future queries are unknown at write time, so early filtering and semantic extraction may discard execution details essential to later tasks~\cite{zhang2026faultymem,fan2026dejavubench}. COAT defers these operations until retrieval, when it can use the current query to identify relevant actions, observations, and state transitions within each trajectory~\cite{zhou2026jitmem,wang2026skilltta}.
On long-horizon tasks, the agent reads the same injected memory at every step~\cite{zheng2026trajectorydb}.
For plan $p$ on query $q$, let $T_{\mathrm{ret}}(p,q)$ count LLM tokens used for retrieval, $|M(p,q)|$ the memory tokens per step, and $S(p,q)$ the number of agent steps.
At step $s$, $H_s$ counts history tokens excluding injected memory and $O_s$ counts output tokens.
Total token use is $T(p,q) = T_{\mathrm{ret}}(p,q) + \sum_{s=1}^{S(p,q)}(|M(p,q)| + H_s + O_s)$.

We define the \emph{memory injection tax} as the \mbox{$|M(p,q)| \cdot S(p,q)$} input tokens spent on injected memory per episode.
Relevant trajectories can save enough steps to lower $T(p,q)$ despite longer prompts.
Noisy trajectories can inflate $|M(p,q)|$ and cause detours that increase $S(p,q)$.
An LLM-based extraction operation can filter out this noise before injection, but the extra call increases $T_{\mathrm{ret}}(p,q)$.
Trajectory retrieval and injection thus introduce a quality--cost trade-off.
COAT addresses it by jointly optimizing the structure and configuration of trajectory retrieval plans.

\subsection[Joint Plan and Configuration Search]{{Joint Plan and Configuration Search}}
\label{sec:retrieval-plans}
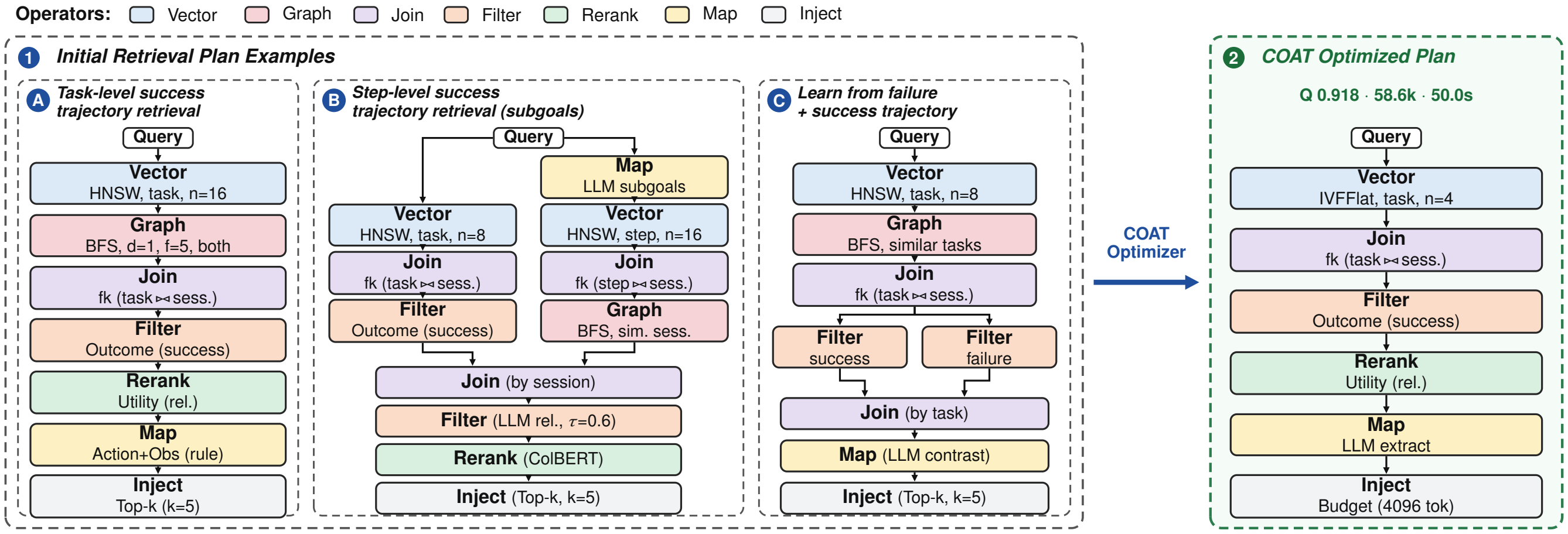
\begin{figure*}[!t]
\centering

  \centering

\definecolor{tpInk}{HTML}{111111}%
\definecolor{tpLine}{HTML}{262626}%
\definecolor{tpFrame}{HTML}{555555}%
\definecolor{tpNavy}{HTML}{1F4E9C}%
\definecolor{tpVec}{HTML}{DCE9F7}%
\definecolor{tpGrp}{HTML}{F6D3D6}%
\definecolor{tpJoin}{HTML}{E6DDF3}%
\definecolor{tpFlt}{HTML}{FBDCC8}%
\definecolor{tpRrk}{HTML}{D9EFDF}%
\definecolor{tpMap}{HTML}{FDF0C2}%
\definecolor{tpInj}{HTML}{F1F3F5}%
\definecolor{tpBgNew}{HTML}{F5FBF7}%
\definecolor{tpBorderNew}{HTML}{2E7D4F}%
\definecolor{tpGain}{HTML}{1B6E3A}%
\definecolor{tpImpl}{HTML}{6B3FA0}%
\definecolor{tpParam}{HTML}{0E7490}%

\begin{tikzpicture}[x=1pt,y=1pt,
  font=\fontfamily{phv}\fontsize{6.1}{6.6}\selectfont,text=tpInk,
  tpop/.style={draw=tpLine,rounded corners=2.0pt,line width=.60pt,
    align=center,inner xsep=1.4pt,inner ysep=0.7pt,minimum height=13.2pt},
  tpone/.style={draw=tpLine,rounded corners=2.0pt,line width=.60pt,
    align=center,inner xsep=1.6pt,inner ysep=0.7pt,minimum height=10.0pt},
  tparr/.style={draw=tpInk,line width=.60pt,-{Triangle[length=2.2pt,width=1.9pt]}},
  tpcard/.style={fill=white,draw=tpFrame,line width=.55pt,dash pattern=on 2.5pt off 1.6pt,rounded corners=2.8pt},
  tpbadge/.style={circle,fill=tpNavy,text=white,inner sep=0.75pt,
    font=\fontfamily{phv}\fontsize{5.4}{5.4}\selectfont\bfseries},
  tpq/.style={draw=tpLine,fill=white,rounded corners=1.6pt,line width=.56pt,
    inner xsep=3.2pt,inner ysep=0.65pt,font=\fontfamily{phv}\fontsize{5.5}{5.7}\selectfont\bfseries}]

\node[anchor=west,font=\fontfamily{phv}\fontsize{6.0}{6.4}\selectfont\bfseries] at (0,165) {Operators:};
\foreach \lx/\lcol/\lname in {40/tpVec/Vector, 77/tpGrp/Graph, 112/tpJoin/Join, 141/tpFlt/Filter, 173/tpRrk/Rerank, 212/tpMap/Map, 243/tpInj/Inject}{
  \draw[fill=\lcol,draw=tpLine,line width=.55pt,rounded corners=1.2pt] (\lx,162.5) rectangle (\lx+7.5,167.5);
  \node[anchor=west,font=\fontfamily{phv}\fontsize{5.7}{6.2}\selectfont] at (\lx+8.8,165) {\lname};
}

\draw[fill=white,draw=tpFrame,line width=.68pt,dash pattern=on 3.2pt off 2.0pt,rounded corners=3.6pt]
  (0,0) rectangle (346,158);
\node[tpbadge] at (7.5,151.2) {1};
\node[anchor=west,font=\fontfamily{phv}\fontsize{6.2}{6.6}\selectfont\bfseries\itshape,text=tpInk]
  at (13.0,151.2) {Initial Retrieval Plan Examples};

\draw[tpcard] (4,4) rectangle (94,144);
\node[tpbadge] at (10.5,137.5) {A};
\node[anchor=west,font=\fontfamily{phv}\fontsize{5.3}{5.8}\selectfont\bfseries\itshape,align=left,inner sep=0pt]
  at (16.0,136.6) {Task-level success\\trajectory retrieval};

\node[tpq] (aq) at (49.0,125.4) {Query};
\node[tpop,fill=tpVec,minimum width=82pt]  (a1) at (49.0,110.8) {\textbf{Vector}\\{\fontsize{5.4}{5.8}\selectfont HNSW, task, n=16}};
\node[tpop,fill=tpGrp,minimum width=82pt]  (a2) at (49.0,94.0)  {\textbf{Graph}\\{\fontsize{5.4}{5.8}\selectfont BFS, d=1, f=5, both}};
\node[tpop,fill=tpJoin,minimum width=82pt] (a3) at (49.0,77.2)  {\textbf{Join}\\{\fontsize{5.4}{5.8}\selectfont fk (task\,$\bowtie$\,sess.)}};
\node[tpop,fill=tpFlt,minimum width=82pt]  (a4) at (49.0,60.4)  {\textbf{Filter}\\{\fontsize{5.4}{5.8}\selectfont Outcome (success)}};
\node[tpop,fill=tpRrk,minimum width=82pt]  (a5) at (49.0,43.6)  {\textbf{Rerank}\\{\fontsize{5.4}{5.8}\selectfont Utility (rel.)}};
\node[tpop,fill=tpMap,minimum width=82pt]  (a6) at (49.0,26.8)  {\textbf{Map}\\{\fontsize{5.4}{5.8}\selectfont Action+Obs (rule)}};
\node[tpop,fill=tpInj,minimum width=82pt]  (a7) at (49.0,10.2)  {\textbf{Inject}\\{\fontsize{5.4}{5.8}\selectfont Top-k (k=5)}};

\draw[tparr] (aq.south) -- (a1.north);
\draw[tparr] (a1.south) -- (a2.north);
\draw[tparr] (a2.south) -- (a3.north);
\draw[tparr] (a3.south) -- (a4.north);
\draw[tparr] (a4.south) -- (a5.north);
\draw[tparr] (a5.south) -- (a6.north);
\draw[tparr] (a6.south) -- (a7.north);

\draw[tpcard] (99,4) rectangle (237,144);
\node[tpbadge] at (105.5,137.5) {B};
\node[anchor=west,font=\fontfamily{phv}\fontsize{5.3}{5.8}\selectfont\bfseries\itshape,align=left,inner sep=0pt]
  at (111.0,136.6) {Step-level success\\trajectory retrieval (subgoals)};

\node[tpq] (bq) at (168,125.4) {Query};

\node[tpop,fill=tpVec,minimum width=60pt]  (blv) at (134,97.4) {\textbf{Vector}\\{\fontsize{5.3}{5.7}\selectfont HNSW, task, n=8}};
\node[tpop,fill=tpJoin,minimum width=60pt] (blj) at (134,82.0) {\textbf{Join}\\{\fontsize{5.3}{5.7}\selectfont fk (task\,$\bowtie$\,sess.)}};
\node[tpop,fill=tpFlt,minimum width=60pt]  (blf) at (134,66.6) {\textbf{Filter}\\{\fontsize{5.3}{5.7}\selectfont Outcome (success)}};

\node[tpop,fill=tpMap,minimum width=60pt]  (brs) at (202,112.8) {\textbf{Map}\\{\fontsize{5.3}{5.7}\selectfont LLM subgoals}};
\node[tpop,fill=tpVec,minimum width=60pt]  (brv) at (202,97.4)  {\textbf{Vector}\\{\fontsize{5.3}{5.7}\selectfont HNSW, step, n=16}};
\node[tpop,fill=tpJoin,minimum width=60pt] (brj) at (202,82.0)  {\textbf{Join}\\{\fontsize{5.3}{5.7}\selectfont fk (step\,$\bowtie$\,sess.)}};
\node[tpop,fill=tpGrp,minimum width=60pt]  (brg) at (202,66.6)  {\textbf{Graph}\\{\fontsize{5.3}{5.7}\selectfont BFS, sim. sess.}};

\node[tpone,fill=tpJoin,minimum width=98pt] (bmj) at (168,46.8) {\textbf{Join} {\fontsize{5.4}{5.8}\selectfont (by session)}};
\node[tpone,fill=tpFlt,minimum width=98pt]  (bmf) at (168,34.4) {\textbf{Filter} {\fontsize{5.4}{5.8}\selectfont (LLM rel., $\tau$=0.6)}};
\node[tpone,fill=tpRrk,minimum width=98pt]  (bmr) at (168,22.0) {\textbf{Rerank} {\fontsize{5.4}{5.8}\selectfont (ColBERT)}};
\node[tpone,fill=tpInj,minimum width=98pt]  (bmi) at (168,9.6)  {\textbf{Inject} {\fontsize{5.4}{5.8}\selectfont (Top-k, k=5)}};

\draw[tparr] (bq.west) -| (blv.north);
\draw[tparr] (bq.east) -| (brs.north);
\draw[tparr] (blv.south) -- (blj.north);
\draw[tparr] (blj.south) -- (blf.north);
\draw[tparr] (brs.south) -- (brv.north);
\draw[tparr] (brv.south) -- (brj.north);
\draw[tparr] (brj.south) -- (brg.north);
\draw[tparr] (blf.south) -- (134,56.5) -| ($(bmj.north)+(-18,0)$);
\draw[tparr] (brg.south) -- (202,56.5) -| ($(bmj.north)+(18,0)$);
\draw[tparr] (bmj.south) -- (bmf.north);
\draw[tparr] (bmf.south) -- (bmr.north);
\draw[tparr] (bmr.south) -- (bmi.north);

\draw[tpcard] (242,4) rectangle (342,144);
\node[tpbadge] at (248.5,137.5) {C};
\node[anchor=west,font=\fontfamily{phv}\fontsize{5.3}{5.8}\selectfont\bfseries\itshape,align=left,inner sep=0pt]
  at (254.0,136.6) {Learn from failure\\+ success trajectory};

\node[tpq] (cq) at (292,125.4) {Query};
\node[tpop,fill=tpVec,minimum width=78pt]  (cv)  at (292,110.6) {\textbf{Vector}\\{\fontsize{5.4}{5.8}\selectfont HNSW, task, n=8}};
\node[tpop,fill=tpGrp,minimum width=78pt]  (cg)  at (292,94.4)  {\textbf{Graph}\\{\fontsize{5.4}{5.8}\selectfont BFS, similar tasks}};
\node[tpop,fill=tpJoin,minimum width=78pt] (cj0) at (292,78.2)  {\textbf{Join}\\{\fontsize{5.4}{5.8}\selectfont fk (task\,$\bowtie$\,sess.)}};

\node[tpop,fill=tpFlt,minimum width=43pt] (cfs) at (268,58.2) {\textbf{Filter}\\{\fontsize{5.4}{5.8}\selectfont success}};
\node[tpop,fill=tpFlt,minimum width=43pt] (cff) at (316,58.2) {\textbf{Filter}\\{\fontsize{5.4}{5.8}\selectfont failure}};

\node[tpone,fill=tpJoin,minimum width=86pt] (cmj) at (292,36.8) {\textbf{Join} {\fontsize{5.4}{5.8}\selectfont (by task)}};
\node[tpone,fill=tpMap,minimum width=86pt]  (cmm) at (292,23.2) {\textbf{Map} {\fontsize{5.4}{5.8}\selectfont (LLM contrast)}};
\node[tpone,fill=tpInj,minimum width=86pt]  (cmi) at (292,9.6)  {\textbf{Inject} {\fontsize{5.4}{5.8}\selectfont (Top-k, k=5)}};

\draw[tparr] (cq.south) -- (cv.north);
\draw[tparr] (cv.south) -- (cg.north);
\draw[tparr] (cg.south) -- (cj0.north);
\draw[tparr] (cj0.south) -- (292,68.6) -| (cfs.north);
\draw[tparr] (cj0.south) -- (292,68.6) -| (cff.north);
\draw[tparr] (cfs.south) -- (268,47.4) -| ($(cmj.north)+(-16,0)$);
\draw[tparr] (cff.south) -- (316,47.4) -| ($(cmj.north)+(16,0)$);
\draw[tparr] (cmj.south) -- (cmm.north);
\draw[tparr] (cmm.south) -- (cmi.north);

\draw[draw=tpNavy,line width=1.65pt,-{Triangle[length=4.6pt,width=4.4pt]}] (349.5,79.0) -- (383.5,79.0);
\node[anchor=south,align=center,font=\fontfamily{phv}\fontsize{5.5}{6.0}\selectfont\bfseries,text=tpNavy]
  at (366.5,82.5) {COAT\\Optimizer};

\draw[fill=tpBgNew,draw=tpBorderNew,line width=.82pt,dash pattern=on 3.0pt off 1.8pt,rounded corners=3.6pt]
  (387,0) rectangle (500,158);
\node[tpbadge,fill=tpGain] at (394.5,151.2) {2};
\node[anchor=west,font=\fontfamily{phv}\fontsize{6.1}{6.5}\selectfont\bfseries\itshape,text=tpGain]
  at (400.0,151.2) {COAT Optimized Plan};
\node[anchor=center,font=\fontfamily{phv}\fontsize{5.4}{5.8}\selectfont\bfseries,text=tpGain]
  at (443.5,139.2) {Q 0.918 $\cdot$ 58.6k $\cdot$ 50.0s};

\node[tpq] (nq) at (443.5,125.4) {Query};
\node[tpop,fill=tpVec,minimum width=100pt]  (n1) at (443.5,109.2) {\textbf{Vector}\\{\fontsize{5.5}{5.9}\selectfont IVFFlat, task, n=4}};
\node[tpop,fill=tpJoin,minimum width=100pt] (n2) at (443.5,89.4)  {\textbf{Join}\\{\fontsize{5.5}{5.9}\selectfont fk (task\,$\bowtie$\,sess.)}};
\node[tpop,fill=tpFlt,minimum width=100pt]  (n3) at (443.5,69.6)  {\textbf{Filter}\\{\fontsize{5.5}{5.9}\selectfont Outcome (success)}};
\node[tpop,fill=tpRrk,minimum width=100pt]  (n4) at (443.5,49.8)  {\textbf{Rerank}\\{\fontsize{5.5}{5.9}\selectfont Utility (rel.)}};
\node[tpop,fill=tpMap,minimum width=100pt]  (n5) at (443.5,30.0)  {\textbf{Map}\\{\fontsize{5.5}{5.9}\selectfont LLM extract}};
\node[tpop,fill=tpInj,minimum width=100pt]  (n6) at (443.5,10.2)  {\textbf{Inject}\\{\fontsize{5.5}{5.9}\selectfont Budget (4096 tok)}};

\draw[tparr] (nq.south) -- (n1.north);
\draw[tparr] (n1.south) -- (n2.north);
\draw[tparr] (n2.south) -- (n3.north);
\draw[tparr] (n3.south) -- (n4.north);
\draw[tparr] (n4.south) -- (n5.north);
\draw[tparr] (n5.south) -- (n6.north);

\end{tikzpicture}

\caption{Left: three retrieval plan examples (Plans~A, B, and~C) over an experience graph. Right: an optimized plan returned by the COAT optimizer on the ScienceWorld dataset.}
\label{fig:three-plans}
\end{figure*}

Different retrieval plans use past experience in different ways. As the left panel of Figure~\ref{fig:three-plans} illustrates, Plan~A performs task-level reuse of successful trajectories from similar tasks, Plan~B performs step-level retrieval by using a semantic \texttt{Map} to decompose the query into subgoals, and Plan~C pairs successful and failed trajectories so an LLM can contrast critical decisions and distill insights~\cite{ma2026skillgen}. Each strategy spans many variants differing in topology and operator order, as well as configurations such as operator implementations and the format of injected trajectories.\looseness=-1

\begin{figure*}[!t]
\noindent\begin{minipage}[c]{\columnwidth}
\centering
{\phantomsubcaption\label{fig:parameter-interaction}}%
{\phantomsubcaption\label{fig:joint-vs-staged-tok}}%
{\phantomsubcaption\label{fig:joint-vs-staged-lat}}%
\includegraphics[width=\columnwidth]{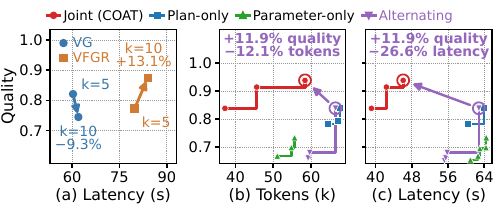}
\caption{ScienceWorld plan--configuration interaction: (a) raising $k$ from 5 to 10 reverses quality across two plans; (b, c) joint search in latent space vs.\ staged search.}
\label{fig:joint-motivation}
\label{fig:joint-vs-staged}
\label{fig:encoding-ablation}
\end{minipage}\hfill
\begin{minipage}[c]{\columnwidth}

  \centering

\definecolor{treeInk}{HTML}{111111}%
\definecolor{treeLine}{HTML}{3A3A3A}%
\definecolor{treeSep}{HTML}{9A9A9A}%
\definecolor{treeTeal}{HTML}{CFE8EE}%
\definecolor{treePeach}{HTML}{FBDCC8}%
\definecolor{treeMint}{HTML}{D9EFDF}%
\definecolor{treeRed}{HTML}{C0392B}%
\begin{tikzpicture}[x=\columnwidth,y=1pt,
  font=\fontfamily{phv}\fontsize{8}{9.4}\selectfont,text=treeInk,
  kept/.style={fill=treeTeal}, cut/.style={fill=white},
  local/.style={fill=treePeach}, best/.style={fill=treeMint,font=\fontfamily{phv}\fontsize{8}{9.4}\selectfont\bfseries},
  cell/.style={draw=treeLine,rounded corners=1.9pt,line width=.74pt,align=center,inner xsep=2pt,inner ysep=1.4pt},
  branch/.style={draw=black,line width=.63pt,-{Triangle[length=3.2pt,width=2.8pt]}},
  division/.style={draw=treeSep,line width=.5pt,dash pattern=on 2pt off 1.5pt},
  tier/.style={anchor=north west,inner sep=.5pt,font=\fontfamily{phv}\fontsize{7.2}{8.5}\selectfont\bfseries\itshape}]

\def\treecell#1#2#3#4#5#6#7{\node[cell,#1,font=\fontfamily{phv}\fontsize{6.6}{7.7}\selectfont,inner xsep=1.0pt,inner ysep=1.1pt] (#2) at (#3,#4)
  {$\langle$#5, k=#6$\rangle$\\#7};}
\def\treecellraw#1#2#3#4#5#6{\node[cell,#1,font=\fontfamily{phv}\fontsize{6.6}{7.7}\selectfont,inner xsep=1.0pt,inner ysep=1.1pt] (#2) at (#3,#4)
  {$\langle$#5$\rangle$\\#6};}
\def\treeedge#1#2{\draw[branch] (#1.south)--(#2.north);}
\def\prunemark#1#2{\node[text=treeRed,inner sep=0pt] at
  ($(#1.south)!.52!(#2.north)$) {$\boldsymbol{\times}$};}
\foreach \y/\title/\anch/\dy in {-12/Plan Tuner/south west/0.8,-41/Config Tuner/north west/-0.4,-70/{Plan\\[-1.5pt]Tuner}/south west/0.8}{
  \draw[division] (0,\y)--(1,\y);
  \node[tier,anchor=\anch,align=left] at (0,\y+\dy) {\title};}
\treecell{kept}{root}{.50}{0}{V}{5}{0.782/61.2k/53.8s}
\treecell{cut}{pv}{.12}{-29}{V}{5}{0.782/61.2k/53.8s}
\treecell{kept}{pg}{.37}{-29}{VG}{5}{0.821/66.9k/60.3s}
\treecell{cut}{pf}{.625}{-29}{VFGR}{5}{0.773/68.6k/79.8s}
\treecell{cut}{pj}{.875}{-29}{VJFRM}{5}{0.820/70.0k/65.0s}
\treecell{kept}{keepk}{.26}{-58}{VG}{5}{0.821/66.9k/60.3s}
\treecell{cut}{cutk}{.72}{-58}{VG}{10}{0.745/80.0k/62.0s}
\treecell{local}{local}{.12}{-87}{VG}{5}{0.821/66.9k/60.3s}
\treecell{cut}{alt}{.365}{-87}{VFGR}{5}{0.773/68.6k/79.8s}
\treecell{cut}{miss}{.615}{-87}{VFGR}{10}{0.874/85.4k/84.0s}

\treecellraw{best}{global}{.87}{-87}{VJFRM, 4k tok}{0.918/58.6k/50.0s}
\foreach \child in {pv,pg,pf,pj}{\treeedge{root}{\child}}
\foreach \child in {keepk,cutk}{\treeedge{pg}{\child}}
\foreach \child in {local,alt}{\treeedge{keepk}{\child}}
\draw[branch,dashed,draw=treeInk] (cutk.south) -- (miss.north);
\draw[branch,dashed,draw=treeInk] (pj.south) .. controls (0.94,-50) and (0.94,-66) .. (global.north);
\foreach \child in {pv,pf,pj}{\prunemark{root}{\child}}
\prunemark{pg}{cutk}
\prunemark{keepk}{alt}
\end{tikzpicture}

\vspace{2pt}
\caption{Alternating tuning on ScienceWorld: $\langle\text{plan},\text{inj.}\rangle$ ($Q$/Tok./Lat.; \texttt{V}: vector, \texttt{G}: graph, \texttt{J}: join, \texttt{F}: filter, \texttt{R}: rerank, \texttt{M}: map) and pruned branches ($\times$). Greedy alternating retains $\langle\texttt{VG},k{=}5\rangle$ and stalls at the local optimum (orange) but misses $\langle\texttt{VFGR},k{=}10\rangle$ and the best static plan $\langle\texttt{VJFRM},4\text{k tok}\rangle$ (green).}
\label{fig:sequential-plan-param-tree}

\end{minipage}
\end{figure*} 

Plan structure and retrieval configuration also interact tightly. In Figure~\ref{fig:parameter-interaction}, raising $k$ from 5 to 10 lowers ScienceWorld quality by 9.3\% under the unfiltered vector--graph plan \texttt{VG} ($0.821 \to 0.745$), yet raises it by {13.1\%} under the vector--filter--graph--rerank plan \texttt{VFGR} ({$0.773 \to 0.874$}). This interaction generalizes beyond a single example, reflecting widespread cross-design-space interdependencies~\cite{zhang2024protox} across all three benchmarks: in 164 controlled single-parameter increases with all other choices fixed, 58.5\% raise quality while 41.5\% lower it, and for 46.4\% of parameter changes tested across multiple plans, whether the change helps or hurts depends on the chosen query plan implementation. These reversals motivate joint search: Figures~\ref{fig:joint-vs-staged-tok}--\ref{fig:joint-vs-staged-lat} show that joint search reaches higher quality at lower token and latency cost than staged tuning in the discrete space, and Figure~\ref{fig:sequential-plan-param-tree} illustrates how discrete-space single-dimension alternating tuners such as ParamILS~\cite{hutter2009paramils} get trapped at $\langle\texttt{VG}, k{=}5\rangle$ and miss $\langle\texttt{VFGR}, k{=}10\rangle$ and the optimal vector--join--filter--rerank--map plan $\langle\texttt{VJFRM}, 4\text{k tok}\rangle$.\looseness=-1

\subsection{Multi-Objective Bayesian Optimization}
\label{sec:bg-mobo}

Jointly optimizing plan structures and configurations forms a multi-objective black-box problem over $\mathcal{X}$, where each plan $x$ yields noisy quality $Q$, tokens $T$, and latency $L$ via $f(x)=(Q,-T,-L)\in\mathbb{R}^3$ (all maximized). Plan $x$ \emph{dominates} $x'$ if $f(x)\ge f(x')$ component-wise with at least one strict inequality, and the \emph{Pareto frontier} $F$ collects all non-dominated plans. Frontier coverage is measured by \emph{hypervolume}, $\mathrm{HV}(F,\mathbf{r})=\mathrm{Vol}(\bigcup_{x\in F}[\mathbf{r},f(x)])$ above reference point $\mathbf{r}\in\mathbb{R}^3$~\cite{daulton2021nehvi}, rewarding higher quality, lower cost, and wider spread. For cross-benchmark comparison, \emph{normalized hypervolume} ($\mathrm{NHV}\in[0,1]$) computes $\mathrm{HV}$ after min--max normalizing $(Q,-T,-L)$ over all evaluated plans per benchmark into $[0,1]^3$ with $\mathbf{r}=\mathbf{0}$~\cite{zhang2026ragstack}.\looseness=-1

Because each evaluation runs expensive agent episodes, only a few dozen plans fit within budget, making \emph{Bayesian optimization} (BO)~\cite{snoek2012practical,tao2025bayesqo} suitable. BO fits a \emph{Gaussian Process} (GP)~\cite{rasmussen2006gpml} with kernel $k(x,x')$ predicting $(\mu(x),\sigma^2(x))$ and iterates four steps: (1)~initialize from seed plans, (2)~pick $x_{\mathrm{next}}=\arg\max_x \alpha_t(x)$ via acquisition $\alpha_t$, (3)~evaluate $f(x_{\mathrm{next}})$, and (4)~update the GP.\looseness=-1

\textbf{Challenges of Discrete Joint Search.} Direct discrete search faces three obstacles: plans vary in query plan structure and active configurations so fixed-length encodings yield mostly invalid plans, discrete edits stall on coupled structure--configuration jumps, and LLM-only generation is slow and lacks systematic coverage. \emph{Latent-space Bayesian optimization} (LSBO)~\cite{kusner2017grammar,tao2025bayesqo,moss2025cowboys} removes these barriers by training a grammar-constrained VAE over a smooth Gaussian space $\mathcal{Z}=\mathbb{R}^d$: single continuous moves update query plan structure and configurations jointly, the decoder turns prior draws into valid plans, and the encoder projects arbitrary existing plans into $\mathcal{Z}$ for learned local exploration.\looseness=-1
\section{COAT Overview}
\label{sec:system}

COAT is a multi-objective optimizer that discovers the quality--cost Pareto frontier for agent trajectory retrieval. A \emph{retrieval plan} $p=(s,\theta)$ defines a query plan structure $s$ with its active configuration $\theta$. Here $s$ specifies the query plan tree topology and operator order. The configuration $\theta$ sets the operator implementations, operator parameters and injection settings.                            
             
\textbf{Inputs and Output.} COAT takes a conditional plan and configuration design space (Table~\ref{tab:trace-search-space}), a historical        
trajectory corpus, and an agent workload evaluated on per-task quality $Q$, tokens $T$, and latency $L$. Given an offline profiling budget $B$  
and a workload quality target $Q_{\mathrm{target}}$ for serving, COAT returns a near-pareto-frontier plan set $C$ and a dynamic plan selector that chooses a plan from $C$ for each query.

\begin{figure}[!tbp]
\centering

  \includegraphics[width=\columnwidth]{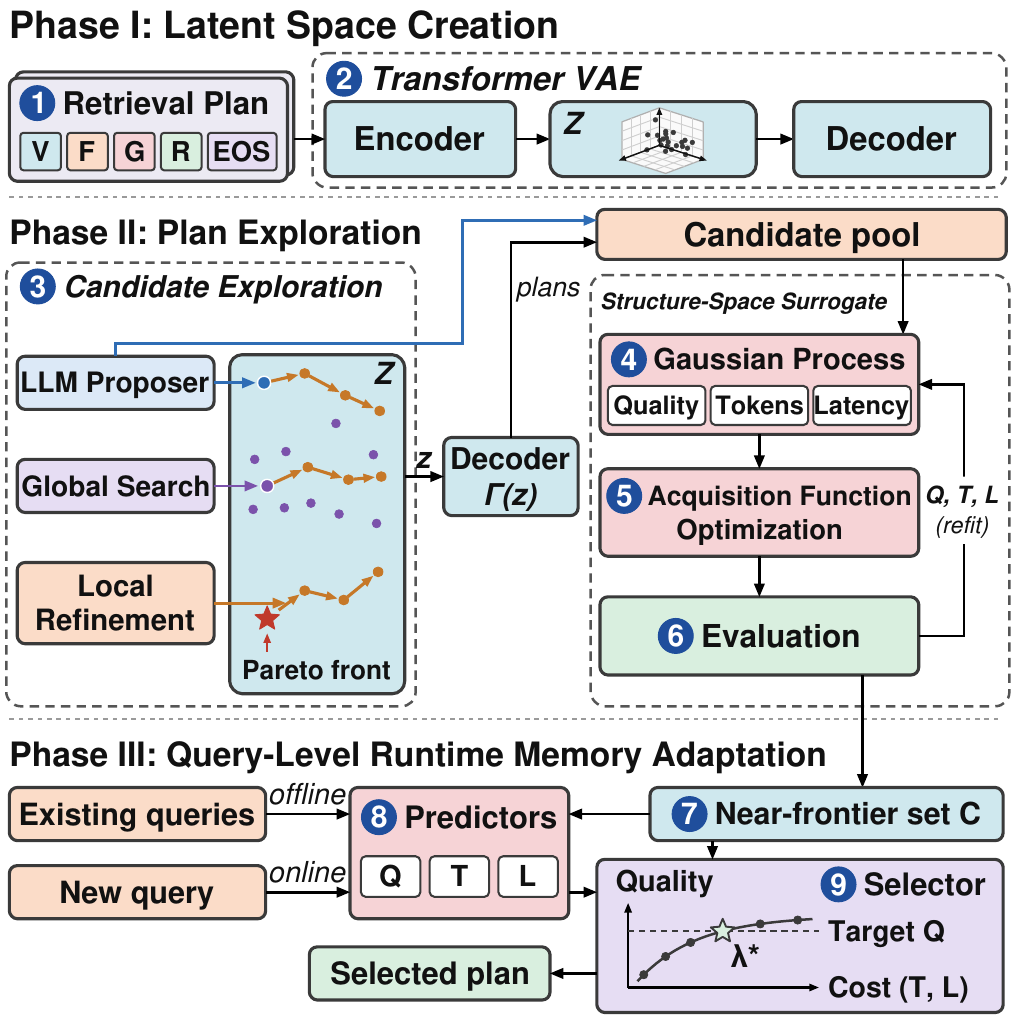}%

\caption[Three-phase COAT architecture]{Three-phase COAT architecture: Phase~I latent space creation (\S\ref{sec:representation}), Phase~II decoupled plan exploration (\S\ref{sec:trace}), and Phase~III query-level runtime memory adaptation (\S\ref{sec:trace-routing}).}
\label{fig:trace-overview}
\end{figure}

\textbf{Three-Phase Workflow (Figure~\ref{fig:trace-overview}).} \emph{Latent space creation} serializes legal retrieval plans into canonical sequences~\figstepblue{1} and trains a grammar-constrained variational autoencoder (VAE)~\figstepblue{2} so every latent point decodes to a valid plan. \emph{Plan exploration} prunes invalid or redundant candidates and explores proposals~\figstepblue{3}: the LLM proposer generates retrieval plans that both enter the candidate pool and are encoded into latent vectors as seeds for local refinement. It then scores candidates via structure-space GPs~\figstepblue{4} and expected-hypervolume acquisition~\figstepblue{5} to profile only the plan with highest acquisition score per round~\figstepblue{6}. \emph{Query-level runtime memory adaptation} retains near-frontier plans $C$~\figstepblue{7}, reuses {exploration records} to train metric predictors~\figstepblue{8}, and sweeps the quality-cost tradeoff weights $\lambda$ offline to trace a dynamic curve, picking deployed weight $\lambda^*$ for $Q_{\mathrm{target}}$ so the dynamic plan selector chooses the top-scoring plan in $C$ for each new query~\figstepblue{9}.
\section{Latent Space Creation}
\label{sec:latent-creation}
\label{sec:representation}

The grammar-constrained VAE embeds variable-length operator trees and active parameters into a continuous space $\mathcal{Z} = \mathbb{R}^d$ so single moves update structure and parameters jointly.

\subsection{Retrieval Plan Representation}
\label{sec:latent-format}

To feed discrete retrieval plans into a VAE, COAT serializes each canonical retrieval plan into a unique postfix integer sequence $x = [x_1, \ldots, x_\ell]$ over a 99-token vocabulary covering all operator types, physical implementations, and active parameter values~\cite{tao2025bayesqo}. Two-branch fork--join plans (e.g., Plan~C in~\autoref{fig:three-plans}) serialize as two-leaf postfix trees with lexicographically ordered branches, sharing identical query-rooted prefixes at execution. Each operator emits one contiguous symbol group containing its operator symbol, implementation symbol, and parameter values. For example, the optimized plan in~\autoref{fig:three-plans} serializes as \code{[Q, VECTOR, ivf, task, n=4, \ldots, INJECT, budget=4096, EOS]}. To encode $x$ into $\mathcal{Z}$, COAT maps each symbol ID $x_i$ to a learned embedding for discrete symbols and a value-aware embedding for numeric fields, adds a learned positional embedding for position $i$, and feeds the $\ell$ vectors into a 6-layer Transformer encoder $\Phi$ ($d_{\mathrm{model}}{=}128$, 8 heads, feed-forward network dimension 512) to obtain the posterior mean $\mu = \mu_\Phi(x) \in \mathbb{R}^d$ and log-variance of $q_\Phi(z \mid x)$.

To decode any latent vector $z \in \mathcal{Z}$ back into a valid plan $\Gamma(z)$ via greedy grammar-masked decoding, COAT enforces plan validity rather than repairing invalid sequences afterward~\cite{tao2025bayesqo}. Starting from an empty prefix, a matching 6-layer Transformer decoder $\Gamma$ (feed-forward network dimension 256) conditions on $z$ and the generated prefix $[x_1, \ldots, x_{t-1}]$ at each step $t$ to produce raw vocabulary logits. A lightweight grammar state machine tracks the output-type stack of open branches, the remaining operator budget, and the next expected parameter slot in the current operator group~\cite{kusner2017grammar}, guaranteeing termination in a legal end-of-sequence state. The decoder greedily appends the highest-scoring legal symbol until emitting the end-of-sequence token, so every $z \in \mathcal{Z}$ decodes to a syntactically valid retrieval plan.

\subsection{Training Encoder and Decoder}
\label{sec:latent-training}

A standard lookup table treats \code{depth=2} and \code{depth=3} as independent token IDs with unrelated vectors, giving the model no hint that 2 and 3 are adjacent. COAT instead computes each numeric token's embedding from its value. Let $\phi_f(v) \in [0,1]$ be the normalized position of value $v$ in field $f$ (linear for small ranges, $\log_2$ for multiplicative ranges). COAT embeds \code{f=v} as $e_f + g(\phi_f(v))$ using a learned field vector $e_f$ and a shared two-layer multilayer perceptron (MLP) $g$, scoring numeric tokens at the decoder with the same construction, and trains the VAE by minimizing:
\begin{equation}
\label{eq:vae-loss}
\begin{aligned}
\mathcal{L}(x) &= -\mathbb{E}_{q_\Phi(z \mid x)}[\log p_\Gamma(x \mid z)]
  + \beta\,\mathrm{KL}(q_\Phi\|\mathcal{N}(0, I_d)) \\
  &\quad+ \frac{\gamma}{|A(x)|}\sum_{(j,f) \in A(x)}
  \bigl(w_{j,f}^{\top}\mu + b_{j,f} - \phi_f(x_{j,f})\bigr)^2 .
\end{aligned}
\end{equation}

The first two terms combine next-symbol reconstruction cross-entropy under $p_\Gamma(x \mid z)$ with a standard-normal KL penalty weighted by $\beta=0.1$~\cite{kingma2014vae,tao2025bayesqo}. The third term, weighted by $\gamma=1$ and normalized by $|A(x)| \ge 1$, where $A(x)$ is the set of active (canonical operator-role slot $j$, numeric field $f$) pairs of $x$, trains a linear head $(w_{j,f}, b_{j,f})$ from encoder mean $\mu$ to predict each active $\phi_f(x_{j,f})$, aligning parameter ordering with linear directions in $\mathcal{Z}$.

\textbf{Why Training the VAE Matters.} The grammar mask alone guarantees only validity, not that nearby points represent related plans. Under Equation~\eqref{eq:vae-loss}, jointly training encoder $\Phi$ and decoder $\Gamma$ groups similar query plan structures and configurations nearby via reconstruction and the $\gamma$-head, while the KL term aligns $\mathcal{Z}$ with $\mathcal{N}(0, I_d)$ without the gaps of a plain autoencoder so Sobol draws and pCN steps stay in well-formed regions~\cite{moss2025cowboys}. At search time, $\Phi$ maps existing plans without a latent vector (seeds, LLM proposals, or transferred plans) to $z_0 = \mu_\Phi(x(p))$ for local refinement (\S\ref{sec:trace-channels}). Trained once on 1M plans, exact reconstruction rises from 49.6\% ($d{=}8$) to 95.2\% ($d{=}32$) and 96.8\% ($d{=}64$), so COAT uses $d{=}32$.\looseness=-1
\section{Plan Exploration}
\label{sec:trace}

\subsection{Design Space}

COAT searches two coupled spaces (Table~\ref{tab:trace-search-space}). The \emph{plan space} defines the plan structure $s$: topology, active operators, execution order and placement, and search or traversal granularity. The \emph{configuration space} defines the implementations, retrieval settings, and conditionally active parameters $\theta$ of those operators.

This \emph{plan--configuration dependency} affects search in three ways. First, plan structure determines which configuration choices exist (e.g., an LLM filter's top-$N$ coverage applies only when an LLM filter is present). Second, operator order determines where a parameter acts and the size of intermediate results it processes: vector seed count bounds graph expansion cost~\cite{liao2026expgraphs}, and placing an LLM filter before graph traversal prunes low-scoring seeds early whereas placing it afterward scores a much larger expanded pool. Third, plan structure can reverse a parameter's effect on quality as shown in Figure~\ref{fig:parameter-interaction}.\looseness=-1

\begin{table}[!tbp]
\centering
\setlength{\belowcaptionskip}{2pt}
\caption{COAT retrieval plan design space.}
\label{tab:trace-search-space}\label{tab:design-space}
\small
\setlength{\tabcolsep}{2.5pt}
\renewcommand{\arraystretch}{0.92}
{
\begin{tabularx}{\columnwidth}{@{}>{\raggedright\arraybackslash\leavevmode}p{.31\columnwidth}%
>{\raggedright\arraybackslash\leavevmode}X@{}}
\toprule
\textbf{Design Space} & \textbf{Example Range} \\
\midrule
\multicolumn{2}{@{}l}{\textbf{Plan structure (topology \& placement)}} \\
Plan topology & Task-level reuse (Plan~A, chain); Step-level subgoal (Plan~B, merge); Contrastive (Plan~C, fork-join) \\
Vector search granularity & Task-level; Step-level \\
Graph traversal granularity & None; Task-level; Session-level; Step-level \\
Operator placement & Filter, Rerank, and LLM stages before or after Graph and Join \\
\midrule
\multicolumn{2}{@{}l}{\textbf{Retrieval config.: Operator implementations \& settings}} \\
Vector & HNSW; IVFFlat \\
Graph & None; BFS; Best-first; Beam search \\
Join & None; Foreign-key (task/step/session); LLM-based \\
Filter & None; Relational (outcome, max steps); LLM \\
Rerank & None; Relational (utility); ColBERT; Cross-encoder; LLM \\
Map & None; Rule-based (compact, {step window}, actions, action+observation); LLM (subgoals, extract, summary, contrast) \\
Injection mode & Top-$k$ count; Token-budget controlled \\
\midrule
\multicolumn{2}{@{}l}{\textbf{Retrieval config.: Operator \& injection parameters}} \\
Vector seeds \& threshold & $n \in \{4,8,16,32,64,128\}$; similarity threshold $\{\text{None}, 0.5, 0.6, 0.7\}$ \\
Graph traversal & depth $\{1\text{--}6\}$; fanout $\{1\text{--}6\}$; dir.\ \{forward, backward, both\}; beam width $\{1,2,4,8\}$ \\
Filter knobs & outcome \{succ., fail.\}; max steps $\{10,20,40\}$; LLM $\tau \in \{0.4,0.6,0.8\}$ \\
LLM coverage \& view & top-$N \in \{4,8,16,32,64,\text{all}\}$; view \{task, summary, actions, action+observation, full\} \\
Format \& injection & Top-$k \in \{3,5,8,10\}$; budget $\{4,8,16,32\}$k tokens \\
\bottomrule
\end{tabularx}}
\end{table}

\subsection{Design Space Pruning}
\label{sec:trace-prune}
Each evaluation runs multi-step agent episodes across this large conditional design space. To minimize profiling cost, COAT prunes invalid, redundant, and unpromising candidates at three stages: before retrieval via rule-based pruning, before agent execution via materialization reuse, and during evaluation via dynamic Pareto early pruning.\looseness=-1

\subsubsection{Rule-Based Heuristic Pruning}
Before running any plan, COAT applies three grammar-enforced rules that cut the raw combinatorial space from approximately $8.25{\times}10^{30}$ to approximately $1.74{\times}10^{20}$ legal plans:
(i)~\emph{dataflow validity} enforces operator input--output types across query, task, session, and step (e.g., graph traversal must follow vector search);
(ii)~\emph{cost control} caps each plan at two branches, ten processing operators, four LLM operators, and at most one graph traversal and one reranker per branch; and
(iii)~\emph{redundancy elimination} drops inactive operator parameters for unused operators and disallows adjacent identical operators.

\subsubsection{Materialization Reuse}
Following cross-task experience reuse~\cite{feng2026expharness,fang2025memp,ouyang2026reasoningbank}, COAT injects retrieved trajectories once at the start of each task. Retrieval is cheap relative to multi-step agent rollouts, so COAT runs retrieval first and hashes the exact formatted prompt string injected into the agent together with the task ID, model, and decoding settings. When a retrieval plan materializes the same trajectories as an already evaluated plan on the same task, COAT skips the agent evaluation and reuses the evaluated task quality, agent tokens, and agent latency measurements.\looseness=-1

\subsubsection{Dynamic Pareto Early Pruning}
To reduce agent execution cost, COAT evaluates each retrieval plan $p$ in batches of approximately $5\%$ of the $N$ tasks in the profiling workload. Let $n_p$ denote the cumulative number of tasks evaluated under $p$. To reduce the risk of premature pruning, COAT begins checking for Pareto dominance once $n_p \geq \lceil N/2 \rceil$ and repeats the check after each subsequent batch.
Using all $n_p$ observations, COAT computes the sample means $(\bar{Q}, \bar{T}, \bar{L})$ and standard errors
$\mathrm{SE}_X = \hat{\sigma}_X / \sqrt{n_p}$ for
$X \in \{Q,T,L\}$, and forms an optimistic estimate
$y_{\mathrm{opt}}(p) = (\bar{Q} + 1.96\,\mathrm{SE}_Q,
-(\bar{T} - 1.96\,\mathrm{SE}_T),
-(\bar{L} - 1.96\,\mathrm{SE}_L))$.
If any fully evaluated plan in history dominates $y_{\mathrm{opt}}(p)$, COAT skips the remaining tasks for $p$.\looseness=-1
\subsection{Decoupled Multi-Objective Bayesian Optimization}
\label{sec:trace-bo}

\subsubsection{Limitations of Pure Latent-Space BO}
Pure latent-space BO (LSBO) fits GP surrogates on latent vectors $z \in \mathcal{Z}$. The latent space works well for proposing valid plans but poorly for predicting their performance. Because the VAE is trained offline on unlabeled plan sequences without quality or cost feedback, distances in $\mathcal{Z}$ reflect token alignment rather than downstream performance~\cite{moss2025cowboys}. Plans that are close in $\mathcal{Z}$ may retrieve very
different trajectories. For example, a small change in the
similarity threshold can exclude a seed from graph expansion
and change the trajectories presented to the agent.
Conversely, distant latent vectors $z_a$ and $z_b$ may decode
to the same plan $\Gamma(z_a)=\Gamma(z_b)=p$.
An observation at $z_a$ may then have little influence on
the GP prediction at $z_b$. Even if the optimizer evaluates
$p$ only once, the GP may still assign different predictions
to the same plan.

\subsubsection{Structure-Space GP Surrogates and Acquisition}
COAT decouples candidate generation from surrogate modeling~\cite{deshwal2021ladder,moss2025cowboys}. Unlike prior decoupled methods that rely on latent sampling alone for single-objective domains with existing object kernels, COAT constructs
an explicit feature representation $\psi(p)$ over operator
implementations, topology, and configurations, so that
latent vectors decoding to the same plan yield identical
GP predictions and uncertainty estimates. It also targets noisy multi-objective optimization over quality, tokens, and latency combining global sampling in latent space, local refinement, and a discrete LLM proposer.\looseness=-1

Before round $t$, COAT forms the GP training set $\mathcal{D}_{t-1}=\{(p_i,\mathbf{y}_i,\boldsymbol{\sigma}_i^2)\}_{i=1}^{n_{t-1}}$ from the $n_{t-1}$ fully profiled plans. For each plan $p_i$, COAT averages quality, token count, and latency over all profiling queries to obtain $\bar{Q}_i$, $\bar{T}_i$, and $\bar{L}_i$. The GP targets $\mathbf{y}_i=(\bar{Q}_i,-\ln\bar{T}_i,-\ln\bar{L}_i)$ have noise variances $\boldsymbol{\sigma}_i^2=(\mathrm{SE}_{i,Q}^2,\mathrm{SE}_{i,T}^2/\bar{T}_i^2,\mathrm{SE}_{i,L}^2/\bar{L}_i^2)$ by the delta method. 

COAT represents each plan $p$ as a canonical feature vector $\psi(p) \in [0,1]^{d_\psi}$:
\begin{equation}
\label{eq:structure-features}
\psi(p) = \bigl(c_1(p), \ldots, c_{|\mathcal{I}|}(p),\,
h_1(p), \ldots, h_M(p)\bigr),
\end{equation}
where $d_\psi = |\mathcal{I}| + M$.
The first $|\mathcal{I}|$ entries count how often each
operator implementation in $\mathcal{I}$
(Table~\ref{tab:trace-search-space}) appears in $p$,
with each count $c_i(p)$ scaled to $[0,1]$.
The remaining $M$ entries $h_j(p)$ describe the plan
topology, operator order, and parameter settings.
They include topology counts, pairwise indicators of the
execution order among \op{Filter}, \op{Rerank}, \op{Map},
\op{Graph}, and \op{Join}, and an indicator for each
parameter's activation paired with its scaled numeric value. COAT measures structural similarity via the MinMax Tanimoto kernel~\cite{tripp2023tanimoto}:
\begin{equation}
\label{eq:tanimoto}
k^{\mathrm{MM}}_o(p, p') = a_o^2 \, \frac{\sum_{j=1}^{d_\psi} \min\bigl(\psi_j(p), \psi_j(p')\bigr)}{\sum_{j=1}^{d_\psi} \max\bigl(\psi_j(p), \psi_j(p')\bigr)},
\end{equation}
where $a_o^2$ is the learned signal variance for objective $o \in \{Q, T, L\}$. Predictions depend only on $\psi(p)$, so identical decoded plans receive identical posteriors and acquisition scores while the VAE handles candidate generation ($\Gamma$) and local-search anchoring ($\Phi$).

To score unseen candidates under noisy multi-objective feedback, COAT uses Monte Carlo noise-aware expected hypervolume improvement, $\alpha_t(p) = \mathrm{qLogNEHVI}(p \mid \mathcal{D}_{t-1}, \mathbf{r}_t)$~\cite{daulton2021nehvi,ament2023logei}, where reference point $\mathbf{r}_t \in \mathbb{R}^3$ sits 10\% below the observed range in $\mathcal{D}_{t-1}$.

\begin{algorithm}[tb]
\small
\caption{Decoupled Multi-Objective BO in COAT}
\label{alg:coat-plan-exploration}
\algrenewcommand\algorithmicrequire{\textbf{Input}}
\algrenewcommand\algorithmicensure{\textbf{Output}}
\begin{algorithmic}[1]
\Require Budget $B$, $n_0\le B$, VAE $(\mu_\Phi,\Gamma)$, retrieval plan feature embedding $\psi$.
\Ensure Pareto frontier $F$ of fully profiled plans and query log $\mathcal{D}_{\mathrm{exp}}$.

\Statex \figstep{1} \textbf{Initialization}
\State Evaluate all $n_0=n_{\mathrm{sobol}}+n_{\mathrm{seed}}+n_{\mathrm{llm}}$ initial plans to completion.
\State Initialize summary log $\mathcal{H}$, query log $\mathcal{D}_{\mathrm{exp}}$, and evaluated set $\mathcal{P}_{\mathrm{eval}}$.
\For{$t = n_0 + 1, \ldots, B$}
  \Statex \hspace{\algorithmicindent}\figstep{2} \textbf{Surrogate Update}
  \State Build GP training set $\mathcal{D}_{t-1}$ from $\mathcal{H}$ and $\mathcal{D}_{\mathrm{exp}}$ for completed plans.
  \State Fit Tanimoto GPs to $(\psi(p_i),\mathbf{y}_i)$ with noise variances $\boldsymbol{\sigma}_i^2$.
  \State Define the acquisition score $\alpha_t(p)=\mathrm{qLogNEHVI}(p\mid\mathcal{D}_{t-1},\mathbf{r}_t)$.
  \Statex \hspace{\algorithmicindent}\figstep{3} \textbf{Candidate Generation \& Scoring}
  \State $S_t^{\mathrm{GS}} \gets$ unseen plans decoded from scrambled Sobol draws.
  \State $S_t^{\mathrm{LLM}} \gets$ valid plans proposed by the LLM after analyzing $\mathcal{H}$.
  \State Select six starting points $A_t$ from the frontier, $S_t^{\mathrm{GS}}$, and $S_t^{\mathrm{LLM}}$.
  \State For each $p\in A_t$, run 16 pCN steps $(\kappa,\eta)$ starting at $z_0=\mu_\Phi(x(p))$.
  \State $S_t^{\mathrm{LR}}\gets$ distinct unseen plans from accepted pCN proposals.
  \State $S_t \gets (S_t^{\mathrm{GS}} \cup S_t^{\mathrm{LLM}} \cup S_t^{\mathrm{LR}}) \setminus \mathcal{P}_{\mathrm{eval}}$.
  \State \textbf{if} $S_t = \varnothing$ \textbf{then break}.
  \State Select $p_t \gets \arg\max_{p \in S_t} \alpha_t(p)$.
  \Statex \hspace{\algorithmicindent}\figstep{4} \textbf{Evaluation}
  \State Profile $p_t$ with materialization reuse and early pruning.
  \State Append $(p_t,q,Q,T,L)$ to $\mathcal{D}_{\mathrm{exp}}$ for each profiled query $q$.
  \State Record the summary and completion flag for $p_t$ in $\mathcal{H}$.
  \State $\mathcal{P}_{\mathrm{eval}}\gets\mathcal{P}_{\mathrm{eval}}\cup\{p_t\}$.
\EndFor
\State \Return the Pareto frontier of retrieval plans $F$ and $\mathcal{D}_{\mathrm{exp}}$.

\end{algorithmic}
\end{algorithm}

\subsubsection{Initialization and Candidate Exploration}
\label{sec:trace-channels}
\label{sec:trace-init}

\textbf{Initialization.}
{COAT first profiles $n_{\mathrm{sobol}}$ distinct
plans decoded from scrambled Sobol points~\cite{tao2025bayesqo}
and $n_{\mathrm{seed}}$ predefined plans (Plans~A--C in
Figure~\ref{fig:three-plans} with default configurations).
The LLM Proposer examines the measured quality, token usage, and latency of these plans and proposes $n_{\mathrm{llm}}$
additional plans by varying operator choices, execution
order, and parameter settings~\cite{zhang2026ragstack,
strand2026agenticautorag}. All $n_0=n_{\mathrm{sobol}}+n_{\mathrm{seed}}+n_{\mathrm{llm}}$
initial plans are evaluated to completion and count toward
$B$.\looseness=-1

\textbf{Candidate Exploration.}
In each round $t>n_0$, COAT collects candidate plans from three sources (Algorithm~\ref{alg:coat-plan-exploration}) to form a pool $S_t$ of distinct, unevaluated plans. \emph{Global Search} transforms scrambled Sobol points into samples from $\mathcal{N}(0,I_d)$ and decodes them until it obtains 1,024 distinct unseen plans, denoted by $S_t^{\mathrm{GS}}$.

The \emph{LLM Proposer} examines how operator choices and
parameter settings affect quality, token usage, and latency across the plans recorded in $\mathcal{H}$. It then proposes new plans by changing the operators, their execution order, or their parameters. COAT retains only grammar-valid proposals in $S_t^{\mathrm{LLM}}$.

\emph{Local Refinement} uses six starting points $A_t$. COAT takes up to two plans from each of $S_t^{\mathrm{GS}}$ and $S_t^{\mathrm{LLM}}$ by descending acquisition score $\alpha_t(p)$ and the rest from the frontier by descending mean quality.
For each $p\in A_t$, COAT initializes the chain at the VAE posterior mean $z_0=\mu_\Phi(x(p))$. The postfix integer sequence $x(p)$ encodes the plan's operators, implementations, and active parameter values (\S\ref{sec:latent-format}).
Since $\alpha_t(\Gamma(z))$ is non-differentiable, COAT runs 16 preconditioned Crank--Nicolson (pCN) steps~\cite{cotter2013mcmc} per starting point. Each step proposes $z'=\sqrt{1-\eta^2}\,z+\eta\,\nu$ with $\nu\sim\mathcal{N}(0,I_d)$ and step size $\eta{=}0.25$, accepting $z'$ with probability $\min\{1,\exp([\alpha_t(\Gamma(z'))-\alpha_t(\Gamma(z))]/\kappa)\}$ at temperature $\kappa{=}0.1$. The distinct unseen plans $\Gamma(z')$ from accepted proposals form $S_t^{\mathrm{LR}}$.\looseness=-1

COAT removes all previously evaluated plans $\mathcal{P}_{\mathrm{eval}}$, including those pruned early, from the union of the three sets. It then evaluates $p_t=\arg\max_{p\in S_t}\alpha_t(p)$.\looseness=-1
\section[Query-Level Runtime Memory Adaptation]{{Query-Level Runtime Memory Adaptation}}
\label{sec:trace-routing}

\subsection{Motivation and Problem Formulation}
\label{sec:route-motivation}

Queries within the same agent workload can benefit from
different retrieval plans~\cite{shridhar2021alfworld,
wang2022scienceworld,yao2022webshop}.
For example, in ScienceWorld, an electrical circuit task
may only require a successful trajectory that demonstrates
the wiring procedure (Plan~A in Figure~\ref{fig:three-plans}).
A biological classification task, however, may benefit
from comparing successful and failed attempts to distinguish
similar species (Plan~C).
The cost of injecting these trajectories also depends on
the task horizon, as the agent rereads the injected memory
at every step. A fixed retrieval plan may therefore omit
useful experiences for some queries and incur unnecessary
token and latency costs for others. Prior work on RAG has also shown the benefits of selecting
pipeline configurations per query~\cite{pan2026brane,ray2025metis}.

Plan exploration produces a Pareto frontier $F$ over
quality $Q$, token usage $T$, and latency $L$, together
with per-query execution records $\mathcal{D}_{\mathrm{exp}}$.
COAT reuses these records to learn a \emph{dynamic plan
selector} $\pi_\lambda : \mathcal{W} \to C$, where
$\mathcal{W}$ denotes the query domain and $C$ is a set
of fully profiled plans on or near the frontier.
For a given trade-off weight $\lambda \geq 0$, the selector
chooses the plan with the highest predicted utility for
each query $q \in \mathcal{W}$,
\begin{equation}
\label{eq:route-tradeoff}
\pi_\lambda(q) = \operatorname*{arg\,max}_{c \in C}\;
U_\lambda(c, q).
\end{equation}
COAT trains three shared predictors to estimate
$\hat{Q}(c,q)$, $\ln\hat{T}(c,q)$, and $\ln\hat{L}(c,q)$.
By varying $\lambda$ offline, COAT evaluates different
quality--cost trade-offs and selects $\lambda^*$ for
the workload quality target $Q_{\mathrm{target}}$.
Plan selection requires no additional profiling runs
or serving-time LLM calls.\looseness=-1

\subsection{Predictor Training}
\label{sec:route-train}
\label{sec:route-prune}

\subsubsection{Near-Frontier Candidate Relaxation}
Scoring every explored plan for each incoming query increases
the overhead of plan selection. Restricting the candidate set
to the Pareto frontier $F$, however, may exclude useful plans.
A plan dominated on average across the profiling workload
may still outperform frontier plans on a subset of queries.
Moreover, with a limited number of profiling tasks, small
variations in the measured quality and cost can change which
plans appear on the frontier.

COAT expands $F$ into a near-frontier candidate set $C$.
We retain a fully profiled plan $c$ if there exists a plan
$v \in F$ such that
\begin{equation}
\begin{aligned}
\bar{Q}(v)-\bar{Q}(c) &\leq \varepsilon_Q, \\
\bar{T}(c) &\leq (1+\varepsilon_C)\bar{T}(v), \\
\bar{L}(c) &\leq (1+\varepsilon_C)\bar{L}(v),
\end{aligned}
\end{equation}
where $\bar{Q}(c)$, $\bar{T}(c)$, and $\bar{L}(c)$ denote
the mean quality, token usage, and latency of plan $c$ over
the profiling workload. We set $\varepsilon_Q=0.02$ and
$\varepsilon_C=0.25$, allowing a quality loss of up to
two percentage points and an increase of up to 25\% in
each cost metric relative to the same frontier plan.
COAT trains the predictors and performs online plan
selection over $C$.\looseness=-1

\subsubsection{Shared Predictor Training and Ensemble Learning}
The plan descriptor $\psi(c)$ in Equation~\eqref{eq:structure-features} is a structural embedding that lets the predictors generalize across similar plans. For each $c\in C$ and profiling query $q_i$, COAT concatenates the plan and query embeddings $[\psi(c);\,e(q_i)]$ to predict $Q(c,q_i)$, $\ln T(c,q_i)$, and $\ln L(c,q_i)$. Quality, tokens, and latency exhibit different smoothness and noise characteristics across benchmarks. Each predictor combines five model families via non-negative convex stacking on task-grouped $K$-fold out-of-fold (OOF) validation predictions: regularized linear models, radial basis function (RBF) kernel models~\cite{williams2000nystrom}, shallow MLPs, Random Forest, and LightGBM~\cite{ke2017lightgbm}, before refitting final serving predictors on all $N$ profiling tasks.

\subsection{Utility Scoring and Dynamic Frontier Calibration}
\label{sec:route-sweep}

\textbf{Per-Query Utility Scoring.}
For each query $q$ and candidate plan $c \in C$, COAT
predicts task quality $\hat{Q}(c,q)$, token usage
$\hat{T}(c,q)$, and latency $\hat{L}(c,q)$.
We normalize token usage and latency by their means
$T_{\mathrm{ref}}$ and $L_{\mathrm{ref}}$ across all
candidate plans and profiling queries.
COAT computes the utility of each plan as
follows~\cite{marler2010weighted}:
\begin{equation}
\label{eq:route-utility}
U_\lambda(c,q) = \hat{Q}(c,q) -
\lambda\!\left(
w_T\frac{\hat{T}(c,q)}{T_{\mathrm{ref}}}
+ w_L\frac{\hat{L}(c,q)}{L_{\mathrm{ref}}}
\right),
\end{equation}
where $w_T,w_L \geq 0$ specify the relative importance
of token usage and latency, with $w_T+w_L=1$.
We set $w_T=w_L=0.5$ by default.
The trade-off weight $\lambda \geq 0$ determines how much
COAT penalizes cost relative to quality.
For a given $\lambda$, COAT selects the plan with the
highest predicted utility (Equation~\eqref{eq:route-tradeoff}).
\looseness=-1

\textbf{Offline Calibration.}
Sweeping $\lambda \in [10^{-3},10^{1.5}]$ traces a dynamic quality--cost Pareto frontier. For each $\lambda$, COAT assigns $c_i=\pi_\lambda(q_i)$ using the DEV set and averages the measured outcomes of $(c_i,q_i)$ from $\mathcal{D}_{\mathrm{exp}}$ over all $N$ queries:\looseness=-1
\begin{equation}
\label{eq:route-replay}
(\bar{Q}_\lambda,\bar{T}_\lambda,\bar{L}_\lambda)
= \frac{1}{N}\sum_{i=1}^{N}
\bigl(Q(c_i,q_i),T(c_i,q_i),L(c_i,q_i)\bigr).
\end{equation}
Given a workload quality target $Q_{\mathrm{target}}$,
COAT selects the $\lambda^*$ satisfying $\bar{Q}_\lambda \geq Q_{\mathrm{target}}$ that minimizes the
weighted cost
\begin{equation}
\label{eq:deploy-cost}
D_\lambda =
w_T\frac{\bar{T}_\lambda}{T_{\mathrm{ref}}}
+ w_L\frac{\bar{L}_\lambda}{L_{\mathrm{ref}}},
\end{equation}
or picks the $\lambda$ with the highest $\bar{Q}_\lambda$ if no $\lambda$ meets the target.\looseness=-1

\subsection[Online Per-Query Plan Selection]{Online Per-Query Plan Selection}
\label{sec:route-online}
When a new agent task $q$ arrives, COAT selects a retrieval plan before the agent takes its first step. It embeds the task description as embedding $e(q)$ and pairs $e(q)$ with the precomputed retrieval plan descriptor embedding $\psi(c)$ of each candidate plan $c \in C$. For each pair $[\psi(c);\,e(q)]$, the trained predictors estimate the quality, tokens, and latency of running the agent on $q$ with plan $c$. COAT then computes $U_{\lambda^*}(c,q)$ (Equation~\eqref{eq:route-utility}) with the $\lambda^*$, $T_{\mathrm{ref}}$, and $L_{\mathrm{ref}}$ fixed during offline calibration, and selects the plan with the highest utility.
\section{Experimental Evaluation}
\label{sec:trace-evaluation}

\subsection{Experimental Setup}
\label{sec:exp-setup}

\textbf{Workloads.} We evaluate COAT on three interactive agent benchmarks shown in Table~\ref{tab:workloads}: \emph{WebShop}~\cite{yao2022webshop} (product buying under attribute and price limits), \emph{ALFWorld}~\cite{shridhar2021alfworld} (household tasks), and \emph{ScienceWorld}~\cite{wang2022scienceworld} (science experiments). Each task pool is split 75\%/15\%/10\% into TRAIN, DEV, and TEST set, with trajectories drawn from human/reference demonstrations and AgentTraj-L~\cite{xi2025agentgym}. The experience graph is built on TRAIN set, DEV set is used for profiling in BO exploration and training metric predictor, while TEST set is held out for final evaluation.\looseness=-1

\begin{table}[!tbp]
\caption{Agent trajectory benchmark sizes, with 75\%/15\%/10\% task splits, average raw trajectory length, and quality metrics.}
\label{tab:workloads}
\centering\footnotesize
\setlength{\tabcolsep}{1.6pt}
\noindent\resizebox{\columnwidth}{!}{%
\begin{tabular}{@{}lrrrrrrl@{}}
\toprule
Benchmark & Traj. & Tasks & TRAIN & DEV & TEST & Steps & Quality ($Q$) \\
\midrule
ALFWorld~\cite{shridhar2021alfworld} & 6,247 & 3,992 & 2,992 & 600 & 400 & 9.0 & Success rate \\
ScienceWorld~\cite{wang2022scienceworld} & 8,771 & 2,276 & 1,707 & 341 & 228 & 46.7 & Score / 100 \\
WebShop~\cite{yao2022webshop} & 3,930 & 4,130 & 3,097 & 620 & 413 & 5.1 & Match reward \\
\bottomrule
\end{tabular}}
\end{table}

\textbf{Agent, Models, and Hardware.} All systems run Qwen3.8-27B~\cite{qwen38_2026} on vLLM~0.23.0~\cite{kwon2023vllm} under standard step limits~\cite{liu2024agentbench,xi2025agentgym,ma2024agentboard} (30 for ALFWorld/ScienceWorld, 10 for WebShop). The Qwen3.8-27B server also executes all retrieval-time LLM operators and memory-baseline LLM stages. Retrieval uses Qwen3-Embedding-0.6B~\cite{zhang2025qwen3embedding} (1,024-dim), GTE-ModernColBERT-v1~\cite{chaffin2025pylate}, and Qwen3-Reranker-0.6B~\cite{zhang2025qwen3embedding} on TriDB~\cite{tridb2026github} inside PostgreSQL~16~\cite{postgresql16} (pgvector~0.8.0~\cite{pgvector2024}) on a Xeon w7-3445 server (40 threads, 125\,GB RAM, two 96\,GB NVIDIA RTX PRO 6000 GPUs).\looseness=-1

\textbf{COAT Configuration and Protocol.} Across all benchmarks, COAT reuses the 32-dimensional VAE from Section~\ref{sec:representation} under a budget of $B{=}50$ evaluations starting from $n_0{=}10$ initial plans. We report 3-run averages across independent optimizer seeds. The LLM Proposer runs on the same local Qwen3.8-27B server to generate up to $|S_t^{\mathrm{LLM}}|{\le}8$ structured proposals per round.\looseness=-1

\textbf{Memory-System Baselines.} In Section~\ref{sec:exp-e2e}, we compare COAT against \emph{NoMemory} (no trajectory retrieval) and six memory systems (Table~\ref{tab:memory-baselines}). {\emph{Mem\textsuperscript{p}}~\cite{fang2025memp}, \emph{ExpeL}~\cite{zhao2024expel}, \emph{A-MEM}~\cite{xu2025amem}, \emph{EXG}~\cite{jin2026exg}, and \emph{G-Memory}~\cite{zhang2025gmemory} are five fixed-pipeline systems evaluated with their published default configurations. \emph{ExpHarness}~\cite{feng2026expharness} runs with its default retrieval hyperparameters and built-in single-objective dynamic policy selection.} We exclude Trellis~\cite{liao2026expgraphs} and TrajectoryDB~\cite{zheng2026trajectorydb} from the baseline runs because Trellis is closed-source and TrajectoryDB is a vision system without a public implementation.\looseness=-1

\textbf{Design-Space Search Baselines.} Table~\ref{tab:exploration-baselines} compares five baselines under the same design space, pruning protocol, and budget of $B{=}50$ evaluations with $n_0{=}10$ initial plans. \emph{Sobol}~\cite{sobol1967distribution} maps points from a scrambled low-discrepancy sequence to valid query plans and their active configurations, covering the design space evenly without a surrogate. \emph{MO-TPE}~\cite{ozaki2020motpe} applies Optuna's~\cite{akiba2019optuna} multi-objective Tree-structured Parzen Estimator (TPE) to the conditional design space. It splits evaluated plans into promising and remaining groups by Pareto rank and hypervolume contribution, and proposes plans that maximize the density ratio between the two groups. \emph{SMAC3}~\cite{lindauer2022smac3} pairs a Random Forest with local search under noise-free ParEGO expected improvement with random Chebyshev weights. \emph{Discrete GP+qLogNParEGO}~\cite{knowles2006parego,daulton2021nehvi} fits noise-aware BoTorch GPs~\cite{balandat2020botorch} over discrete plan vectors with Monte Carlo qLogNParEGO scalarizations. \emph{RAG-PE} (the plan-exploration optimizer of RAG-Stack ~\cite{zhang2026ragstack}) pairs noise-aware discrete GPs with LogNEHVI over stage-guided proposals, refinements, and crossovers without a latent space.

\subsection{End-to-End Comparison with Memory Systems}
\label{sec:exp-e2e}

\textbf{Overall Comparison.} Across all three benchmarks, COAT outperforms NoMemory and all six memory baselines in mean quality, tokens, and latency. Compared with NoMemory, COAT raises quality by 36.6\% on ALFWorld, 45.2\% on ScienceWorld, and 408.8\% (to $5.09\times$) on WebShop, while using 18.1\%--37.7\% fewer tokens and 25.5\%--46.6\% lower latency. Against the six memory baselines, COAT cuts tokens by up to 64.2\% and latency by up to 60.3\%. On ALFWorld and ScienceWorld, similar tasks often share the same execution steps~\cite{shridhar2021alfworld,wang2022scienceworld}, so most memory baselines already retrieve useful trajectories. On WebShop~\cite{yao2022webshop}, similar requests may differ in size, color, or price, and a trajectory that overlooks these differences can lead to an incorrect purchase within the 10-step limit. \emph{COAT} addresses this problem on WebShop with ColBERT reranking, which matches requests and trajectories at the token level, and injects at most three trajectories (Section~\ref{sec:exp-explore}). This selective retrieval is consistent with COAT's larger quality gain on WebShop.

\begin{figure*}[!t]
\centering
\includegraphics[width=\textwidth]{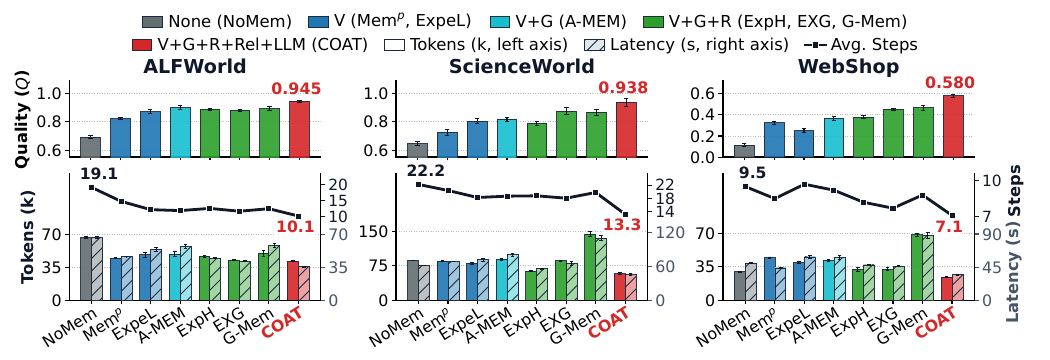}
\caption{Memory-system comparison at peak-quality operating points (top: TEST quality, mean $\pm$ SE; bottom: per-task tokens on left axis, latency and avg.\ steps on split right axis). Ops: \texttt{V} (vector), \texttt{G} (graph), \texttt{R} (rerank), \texttt{Rel} (relational), \texttt{LLM} (semantic).}
\label{fig:memory-operator-ladder}
\end{figure*}

\begin{table}[!tbp]
\caption{Experience-memory baselines. Ops: V (vector), G (graph), R (rerank), Rel (relational), LLM (semantic filter/map/join). $\dagger$ G-Memory also invokes an LLM for reranking and insight synthesis.}
\label{tab:memory-baselines}
\centering\scriptsize
\renewcommand{\arraystretch}{0.86}
\setlength{\aboverulesep}{0.2ex}\setlength{\belowrulesep}{0.2ex}
\setlength{\tabcolsep}{2.5pt}
\resizebox{\columnwidth}{!}{%
\begin{tabular}{@{}l l l c c@{}}
\toprule
System & Memory Store & Retrieval Ops. & \shortstack{Dynamic\\Selection} & \shortstack{Plan\\Optimization} \\
\midrule
NoMemory & n/a & n/a & n/a & n/a \\
Mem\textsuperscript{p}~\cite{fang2025memp} & Vector & V & \faTimes & \faTimes \\
ExpeL~\cite{zhao2024expel} & Vector & V & \faTimes & \faTimes \\
A-MEM~\cite{xu2025amem} & Vec+Graph & V+G & \faTimes & \faTimes \\
ExpHarness~\cite{feng2026expharness} & Vec+Graph & V+G+R & \faCheck & Single-obj. \\
EXG~\cite{jin2026exg} & Vec+Graph & V+G+R & \faTimes & \faTimes \\
G-Memory~\cite{zhang2025gmemory} & Vec+Graph & V+G+R$^\dagger$ & \faTimes & \faTimes \\
\textbf{COAT (ours)} & \textbf{Vec+Graph+Rel} & \textbf{V+G+R+Rel+LLM} & \faCheck & \textbf{Multi-obj.} \\
\bottomrule
\end{tabular}}
\end{table}
\textbf{Effect of Retrieval Operators.} To examine where these gains come from, we group the systems by their retrieval operators (Table~\ref{tab:memory-baselines}) and compare their quality and cost in Figure~\ref{fig:memory-operator-ladder}. 

\textbf{(1)~Vector Retrieval Lifts Quality and Graph Expansion Needs Reranking.} On medium- and long-horizon tasks, vector retrieval raises quality and lowers total tokens despite longer prompts because cutting early trial-and-error steps avoids rereading a growing history: ExpeL raises ALFWorld quality from 0.692 to 0.873 with 36.6\% fewer steps and 27.5\% fewer tokens. However, a semantically similar trajectory may not apply to the current task. Similarity alone entangles temporal, causal, and entity cues~\cite{jiang2026magma} and misses state applicability conditions~\cite{yin2026effectmem,fan2026dejavubench}, so unfiltered traces propagate errors~\cite{xiong2026memory,liao2026expgraphs}. This limitation is visible on WebShop, where exact attributes and price limits matter. ExpeL reaches only 0.251 quality and takes 9.7 steps, compared with 9.5 for NoMemory. Without step savings, the injected trajectories add cost, and ExpeL uses 31.1\% more tokens than NoMemory. A-MEM adds graph traversal to retrieve related trajectories and raises WebShop quality by 45.8\% over ExpeL. Without reranking, graph expansion can also introduce noisy neighbors~\cite{hu2026doesmemory,chhikara2025mem0,cao2025legographrag}. A-MEM uses 1.9\%--10.9\% more tokens than ExpeL across the three benchmarks and increases latency by 6.0\%--12.0\% on ALFWorld and ScienceWorld.

\textbf{(2)~Reranking Helps Unevenly, and LLM Stages Can Raise Cost.} Among the three reranking baselines, only EXG takes fewer steps than A-MEM on all three benchmarks (up to 16.3\%). EXG also cuts tokens by 4.0\%--21.3\% and latency by 18.9\%--27.1\%. It raises quality by 7.0\% on ScienceWorld and 23.5\% on WebShop, but lowers it by 2.1\% on ALFWorld. ExpHarness cuts latency by 17.3\%--30.5\%, yet both ExpHarness and G-Memory take 0.5\%--5.9\% more steps than A-MEM on ALFWorld and ScienceWorld. Adding LLM stages does not ensure better results either. G-Memory uses an LLM for reranking and insight synthesis, but its quality is close to that of EXG on ScienceWorld (0.869 vs.\ 0.874) and WebShop (0.467 vs.\ 0.452), while it uses $1.7\times$ and $2.1\times$ as many tokens. Longer memory increases the memory injection tax at every step, and irrelevant content can distract the agent~\cite{liao2026expgraphs,shi2023distracted,huang2025breaking,yang2025distracted,du2025context,liu2024lost,yang2025cfgm,liang2026lost}. LLM stages therefore need selective inputs and compact outputs, which motivates COAT's design in~(3).

\textbf{(3)~Relational Pushdown, Joint Optimization, and Dynamic Selection Cut LLM Cost.} COAT pushes cheap relational filters, foreign-key joins, and compacts the trajectories before graph traversal and LLM filters, pruning candidates early to cut LLM calls and input size. No fixed retrieval plan fits every workload~\cite{hu2026doesmemory,cao2025legographrag}. COAT therefore jointly optimizes plan structures and configurations against end-to-end rollout outcomes rather than retrieval relevance alone and {selects a plan per query} so LLM stages run only when needed.\looseness=-1

\subsection{Multi-Objective Plan Exploration}
\label{sec:exp-explore}

\begin{table}[!tbp]
\caption{Multi-objective design-space search methods compared in Section~\ref{sec:exp-explore}: \emph{Pareto-Guided} (focuses search on the non-dominated frontier), \emph{Noise-Aware} (models evaluation noise), \emph{HV-Guided Acq.} (direct EHVI instead of scalarization), and \emph{Latent Space} (continuous tree encoding).}
\label{tab:exploration-baselines}
\centering\scriptsize
\renewcommand{\arraystretch}{0.86}
\setlength{\aboverulesep}{0.2ex}\setlength{\belowrulesep}{0.2ex}
\setlength{\tabcolsep}{2.0pt}
\resizebox{\columnwidth}{!}{%
\begin{tabular}{@{}l l l c c c c@{}}
\toprule
Method & Surrogate & Acquisition & \shortstack{Pareto-\\Guided} & \shortstack{Noise-\\Aware} & \shortstack{HV-Guided\\Acq.} & \shortstack{Latent\\Space} \\
\midrule
Sobol & None & None & \faTimes & \faTimes & \faTimes & \faTimes \\
MO-TPE~\cite{ozaki2020motpe} & TPE & Density Ratio & \faCheck & \faTimes & \faTimes & \faTimes \\
SMAC3~\cite{lindauer2022smac3} & RF & ParEGO-EI & \faCheck & \faTimes & \faTimes & \faTimes \\
Discrete GP+qLogNParEGO~\cite{knowles2006parego,daulton2021nehvi} & GP & qLogNParEGO & \faCheck & \faCheck & \faTimes & \faTimes \\
RAG-PE~\cite{zhang2026ragstack} & GP & LogNEHVI & \faCheck & \faCheck & \faCheck & \faTimes \\
\textbf{COAT (ours)} & \textbf{Struct.\ GP} & \textbf{qLogNEHVI} & \faCheck & \faCheck & \faCheck & \faCheck \\
\bottomrule
\end{tabular}}
\end{table}

\textbf{Search Efficiency.} Figure~\ref{fig:search-hv-evaluations} plots frontier NHV on DEV tasks against cumulative exploration tokens. COAT improves steadily to 0.889 on ALFWorld, 0.833 on ScienceWorld, and {0.810} on WebShop, covering up to 113.6\% more NHV than other design-space search methods while cutting exploration tokens by 11.1\%--22.3\% relative to unpruned search.\looseness=-1

\textbf{Frontiers and Operating-Point Savings.} Figure~\ref{fig:measured-test-fronts} plots each method's 3D TEST frontier, and Table~\ref{tab:matched-quality-raw} performs matched-quality frontier evaluation, reading each lowest-cost feasible point via Equation~\eqref{eq:deploy-cost} at 100\%/95\%/90\% of \emph{COAT (fixed)}'s quality. Reading TEST frontiers from DEV-trained plans and predictors avoids DEV-to-TEST quality drift, while deployment fixes $\lambda^*$ offline (\S\ref{sec:route-sweep}). No baseline hits 100\% anywhere or 95\% on WebShop, while only GP+qLogNParEGO hits 95\% on ScienceWorld and SMAC3 hits 90\% on WebShop. \emph{COAT (fixed)} beats every feasible baseline in tokens and latency, and \emph{COAT (dynamic)} has the lowest cost in all nine settings, cutting tokens 14.1\%--60.8\% and latency 24.9\%--69.6\%.\looseness=-1

\begin{table*}[t]
\centering
\color{black}
\setlength{\tabcolsep}{1.15pt}
\renewcommand{\arraystretch}{0.85}
\setlength{\aboverulesep}{0.2ex}\setlength{\belowrulesep}{0.2ex}
\caption{Optimizer comparison at 100\%, 95\%, and 90\% of the best static plan's quality. Each entry is the lowest-cost feasible point on the 3-seed TEST frontier under Equation~\eqref{eq:deploy-cost} with $w_T{=}w_L{=}0.5$, or \texttt{n/a} if unreachable. Columns report $Q$, tokens in thousands, and latency in seconds, with bests shaded in bold.}
\label{tab:matched-quality-raw}
\resizebox{\textwidth}{!}{%
\begin{tabular}{@{}l@{\hspace{4pt}}rrr@{\hspace{4.5pt}}rrr@{\hspace{4.5pt}}rrr@{\hspace{6.5pt}}rrr@{\hspace{4.5pt}}rrr@{\hspace{4.5pt}}rrr@{\hspace{6.5pt}}rrr@{\hspace{4.5pt}}rrr@{\hspace{4.5pt}}rrr@{}}
\toprule
 & \multicolumn{9}{c}{100\% Quality Target} & \multicolumn{9}{c}{95\% Quality Target} & \multicolumn{9}{c}{90\% Quality Target} \\
\cmidrule(lr){2-10}\cmidrule(lr){11-19}\cmidrule(lr){20-28}
 & \multicolumn{3}{c}{ALF (.920)} & \multicolumn{3}{c}{Sci (.918)} & \multicolumn{3}{c}{Web (.564)} & \multicolumn{3}{c}{ALF (.874)} & \multicolumn{3}{c}{Sci (.872)} & \multicolumn{3}{c}{Web (.536)} & \multicolumn{3}{c}{ALF (.828)} & \multicolumn{3}{c}{Sci (.826)} & \multicolumn{3}{c}{Web (.508)} \\
\cmidrule(lr){2-4}\cmidrule(lr){5-7}\cmidrule(lr){8-10}\cmidrule(lr){11-13}\cmidrule(lr){14-16}\cmidrule(lr){17-19}\cmidrule(lr){20-22}\cmidrule(lr){23-25}\cmidrule(lr){26-28}
Method & $Q\uparrow$ & Tok$\downarrow$ & Lat$\downarrow$ & $Q\uparrow$ & Tok$\downarrow$ & Lat$\downarrow$ & $Q\uparrow$ & Tok$\downarrow$ & Lat$\downarrow$ & $Q\uparrow$ & Tok$\downarrow$ & Lat$\downarrow$ & $Q\uparrow$ & Tok$\downarrow$ & Lat$\downarrow$ & $Q\uparrow$ & Tok$\downarrow$ & Lat$\downarrow$ & $Q\uparrow$ & Tok$\downarrow$ & Lat$\downarrow$ & $Q\uparrow$ & Tok$\downarrow$ & Lat$\downarrow$ & $Q\uparrow$ & Tok$\downarrow$ & Lat$\downarrow$ \\
\midrule
Sobol & \multicolumn{3}{c}{\textcolor{gray}{n/a}} & \multicolumn{3}{c}{\textcolor{gray}{n/a}} & \multicolumn{3}{c}{\textcolor{gray}{n/a}} & \multicolumn{3}{c}{\textcolor{gray}{n/a}} & \multicolumn{3}{c}{\textcolor{gray}{n/a}} & \multicolumn{3}{c}{\textcolor{gray}{n/a}} & 0.833 & 69.1 & 67.4 & 0.836 & 94.9 & 81.9 & \multicolumn{3}{c}{\textcolor{gray}{n/a}} \\
MO-TPE & \multicolumn{3}{c}{\textcolor{gray}{n/a}} & \multicolumn{3}{c}{\textcolor{gray}{n/a}} & \multicolumn{3}{c}{\textcolor{gray}{n/a}} & 0.892 & 69.4 & 59.0 & \multicolumn{3}{c}{\textcolor{gray}{n/a}} & \multicolumn{3}{c}{\textcolor{gray}{n/a}} & 0.860 & 58.0 & 50.6 & 0.842 & 71.7 & 77.9 & \multicolumn{3}{c}{\textcolor{gray}{n/a}} \\
SMAC3 & \multicolumn{3}{c}{\textcolor{gray}{n/a}} & \multicolumn{3}{c}{\textcolor{gray}{n/a}} & \multicolumn{3}{c}{\textcolor{gray}{n/a}} & 0.884 & 74.6 & 98.3 & \multicolumn{3}{c}{\textcolor{gray}{n/a}} & \multicolumn{3}{c}{\textcolor{gray}{n/a}} & 0.850 & 50.2 & 53.9 & \multicolumn{3}{c}{\textcolor{gray}{n/a}} & 0.510 & 45.3 & 47.8 \\
RAG-PE & \multicolumn{3}{c}{\textcolor{gray}{n/a}} & \multicolumn{3}{c}{\textcolor{gray}{n/a}} & \multicolumn{3}{c}{\textcolor{gray}{n/a}} & 0.890 & 44.0 & 39.8 & \multicolumn{3}{c}{\textcolor{gray}{n/a}} & \multicolumn{3}{c}{\textcolor{gray}{n/a}} & 0.890 & 44.0 & 39.8 & 0.840 & 78.1 & 104.7 & \multicolumn{3}{c}{\textcolor{gray}{n/a}} \\
GP+qLogNParEGO & \multicolumn{3}{c}{\textcolor{gray}{n/a}} & \multicolumn{3}{c}{\textcolor{gray}{n/a}} & \multicolumn{3}{c}{\textcolor{gray}{n/a}} & 0.897 & 56.4 & 67.2 & 0.875 & 77.1 & 61.4 & \multicolumn{3}{c}{\textcolor{gray}{n/a}} & 0.849 & 46.4 & 49.5 & 0.827 & 67.8 & 58.9 & \multicolumn{3}{c}{\textcolor{gray}{n/a}} \\
\midrule
COAT (fixed) & 0.920 & 44.1 & 48.7 & 0.918 & 58.6 & 50.0 & 0.564 & 25.4 & 46.6 & 0.885 & 38.1 & 35.6 & \cellcolor{gray!18}\textbf{0.918} & 58.6 & 50.0 & \cellcolor{gray!18}\textbf{0.564} & 25.4 & 46.6 & 0.885 & 38.1 & 35.6 & \cellcolor{gray!18}\textbf{0.842} & 47.4 & 45.0 & 0.510 & 24.7 & 44.5 \\
COAT (dyn.) & \cellcolor{gray!18}\textbf{0.925} & \cellcolor{gray!18}\textbf{39.2} & \cellcolor{gray!18}\textbf{30.3} & \cellcolor{gray!18}\textbf{0.938} & \cellcolor{gray!18}\textbf{58.4} & \cellcolor{gray!18}\textbf{46.1} & \cellcolor{gray!18}\textbf{0.580} & \cellcolor{gray!18}\textbf{24.5} & \cellcolor{gray!18}\textbf{35.0} & \cellcolor{gray!18}\textbf{0.900} & \cellcolor{gray!18}\textbf{37.8} & \cellcolor{gray!18}\textbf{29.9} & 0.914 & \cellcolor{gray!18}\textbf{45.6} & \cellcolor{gray!18}\textbf{42.4} & 0.555 & \cellcolor{gray!18}\textbf{23.8} & \cellcolor{gray!18}\textbf{33.6} & \cellcolor{gray!18}\textbf{0.900} & \cellcolor{gray!18}\textbf{37.8} & \cellcolor{gray!18}\textbf{29.9} & 0.838 & \cellcolor{gray!18}\textbf{37.2} & \cellcolor{gray!18}\textbf{39.1} & \cellcolor{gray!18}\textbf{0.555} & \cellcolor{gray!18}\textbf{23.8} & \cellcolor{gray!18}\textbf{33.6} \\
\midrule
\textbf{$\Delta$ vs.\ COAT (fixed) (\%)} & \textbf{\boldmath$+$0.5} & \textbf{\boldmath$-$11.1} & \textbf{\boldmath$-$37.8} & \textbf{\boldmath$+$2.2} & \textbf{\boldmath$-$0.3} & \textbf{\boldmath$-$7.8} & \textbf{\boldmath$+$2.8} & \textbf{\boldmath$-$3.5} & \textbf{\boldmath$-$24.9} & \textbf{\boldmath$+$1.7} & \textbf{\boldmath$-$0.8} & \textbf{\boldmath$-$16.0} & \textbf{\boldmath$-$0.4} & \textbf{\boldmath$-$22.2} & \textbf{\boldmath$-$15.2} & \textbf{\boldmath$-$1.6} & \textbf{\boldmath$-$6.3} & \textbf{\boldmath$-$27.9} & \textbf{\boldmath$+$1.7} & \textbf{\boldmath$-$0.8} & \textbf{\boldmath$-$16.0} & \textbf{\boldmath$-$0.5} & \textbf{\boldmath$-$21.5} & \textbf{\boldmath$-$13.1} & \textbf{\boldmath$+$8.8} & \textbf{\boldmath$-$3.6} & \textbf{\boldmath$-$24.5} \\
\bottomrule
\end{tabular}}
\end{table*}

\begin{figure}[!tbp]
\centering
\includegraphics[width=\columnwidth]{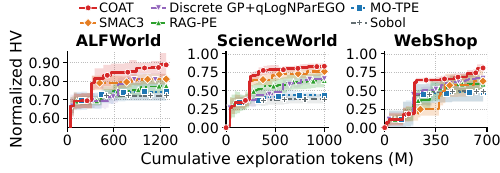}
\caption{Search efficiency: NHV vs.\ cumulative exploration tokens (3-seeds run means with min/max bands).}
\label{fig:search-hv-evaluations}
\label{fig:search-hv-latency-hours}
\end{figure}

\begin{figure}[!tbp]
\centering
\includegraphics[width=\columnwidth]{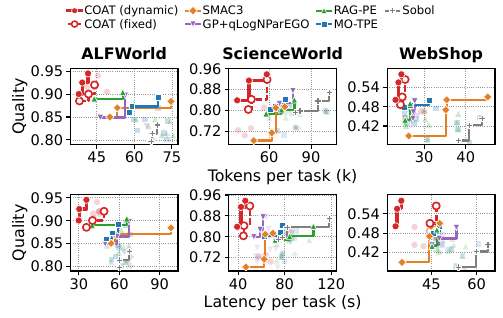}
\caption{TEST Pareto frontiers for tokens (top) and latency (bottom). Faint markers show dominated points.}
\label{fig:measured-test-fronts}
\end{figure}

We inspect each optimizer's peak-quality plan (Table~\ref{tab:matched-quality-raw} and Figure~\ref{fig:measured-test-fronts}), where baselines consistently over-retrieve. On ALFWorld, RAG-PE fetches 128 seeds, expands 64 graph neighbors with cross-encoder reranking, and injects 10 trajectories, whereas \emph{COAT (fixed)} drops reranking and LLM filtering, lifting quality from 0.904 to 0.920 and cutting latency from 65.5\,s to 48.7\,s. On ScienceWorld, Discrete GP+qLogNParEGO fixes every task with 128 vector traversal seeds, graph expansion, cross-encoder reranking, and 8 injected trajectories, while \emph{COAT (fixed)} uses relational filters to reduce the input before the LLM stage and cut tokens from 77.1k to 58.6k. \emph{COAT (dynamic)} {assigns} 64.9\% of tasks to task-level trajectories reuse plans and 35.1\% to step-level trajectories reuse plans, reaching 0.938 quality at 58.4k tokens. On WebShop, SMAC3 uses a two-branch plan that merges a 64-seed vector-search branch with an 8-seed cross-encoder branch under a 4,096-token injection budget, whereas COAT (fixed) pairs 4-seed vector retrieval with ColBERT reranking and injects at most three trajectories, lifting quality from 0.510 to 0.564 and cutting tokens from 45.3k to 25.4k.

\subsection{Dynamic vs.\ Fixed Plan Deployment}
\label{sec:exp-selection}

\textbf{Per-Target Gains.} Deploying the same explored plans dynamically per task (\emph{COAT (dynamic)}) cuts tokens 0.3\%--22.2\% and latency 7.8\%--37.8\% over \emph{COAT (fixed)} across all nine targets in Table~\ref{tab:matched-quality-raw}. At 100\%, it lifts quality 0.5\%--2.8\% while cutting tokens 0.3\%--11.1\% and latency 7.8\%--37.8\%. At 95\%--90\%, per-query adaptation shifts the frontier to lower cost at comparable or higher quality, cutting tokens up to 22.2\% and latency up to 27.9\%.\looseness=-1

\textbf{Predictor Accuracy.} Table~\ref{tab:phase3-predictor-accuracy} compares five single-family predictors against \emph{COAT (Ensemble)} on TEST tasks via MAE ($Q \in [0,1]$), MAPE (\%, Tokens/Latency), Pearson's $r$, and Spearman's $\rho_s$. \emph{COAT (Ensemble)} leads by cutting Quality MAE to 0.091, Token MAPE to 9.4\%, and Latency MAPE to 13.9\% while raising Quality $\rho_s$ to 0.660.\looseness=-1

\begin{table}[!tbp]
\centering\scriptsize
\caption[Predictor accuracy averaged across all three benchmarks]{Predictor accuracy averaged across all three benchmarks: Quality MAE ($Q \in [0,1]$), Token/Latency MAPE (\%), Pearson $r$, and Spearman $\rho_s$.}
\label{tab:phase3-predictor-accuracy}
\renewcommand{\arraystretch}{0.92}
\setlength{\aboverulesep}{0.2ex}\setlength{\belowrulesep}{0.2ex}
\setlength{\tabcolsep}{2.2pt}
\resizebox{\columnwidth}{!}{%
\begin{tabular}{@{}l ccc ccc ccc@{}}
\toprule
 & \multicolumn{3}{c}{Quality} & \multicolumn{3}{c}{Tokens} & \multicolumn{3}{c}{Latency} \\
\cmidrule(lr){2-4}\cmidrule(lr){5-7}\cmidrule(lr){8-10}
Predictor & {MAE} & $r$ & $\rho_s$ &  MAPE & $r$ & $\rho_s$ &  {MAPE} & $r$ & $\rho_s$ \\
\midrule
Linear &  {0.112} & 0.737 & {0.520} & 15.2\% & 0.931 & 0.926 & {17.4\%} & 0.830 & 0.871 \\
RBF Kernel & {0.101} & 0.780 & {0.580} & 15.1\% & 0.909 & 0.930 & {17.3\%} & 0.897 & 0.882 \\
MLP &  {0.099} & 0.780 & {0.609} & 12.6\% & 0.954 & 0.955 & {16.3\%} & 0.931 & 0.896 \\
Random Forest &  {0.101} & 0.785 & {0.594} & 14.5\% & 0.939 & 0.927 & {17.0\%} & 0.925 & 0.875 \\
LightGBM & {0.099} & 0.787 & {0.637} & 11.7\% & 0.974 & 0.967 & {15.5\%} & 0.927 & 0.906 \\
\midrule
\textbf{COAT (Ensemble)} & {\textbf{0.091}} & \textbf{0.817} & {\textbf{0.660}} & {\textbf{9.4\%}} & \textbf{0.979} & \textbf{0.976} & {\textbf{13.9\%}} & \textbf{0.935} & \textbf{0.925} \\
\bottomrule
\end{tabular}}
\end{table}

\subsection{Ablation Studies and System Overhead}
\label{sec:exp-ablation}

\textbf{Joint versus Staged Search.} On ScienceWorld, Figures~\ref{fig:joint-vs-staged-tok}--\ref{fig:joint-vs-staged-lat} compare search strategies from 10 shared initial plans under the same {dynamic plan selector}. \emph{Parameter-only}, which keeps the default semantic-filter plan \texttt{V}$\to$\texttt{F(LLM)}$\to$\texttt{G}$\to$\texttt{R} fixed, stalls at 0.734 TEST quality. \emph{Joint (COAT)} reaches 0.938 TEST quality, beating Alternating tuning by +11.9\% quality with 12.1\% fewer tokens and 26.6\% lower latency.\looseness=-1

\begin{figure}[!tbp]
\centering
\includegraphics[width=\columnwidth]{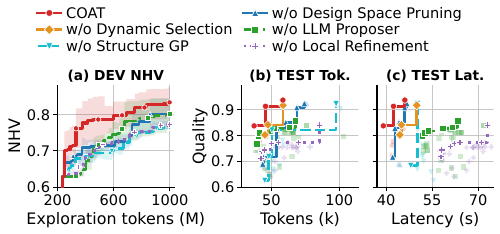}
\caption{ScienceWorld ablations: (a) DEV NHV vs.\ cumulative tokens, (b, c) Pareto frontiers on TEST set.}
\label{fig:sci-ablation}
\end{figure}

\textbf{Bayesian Optimization Ablations.} Figure~\ref{fig:sci-ablation} removes COAT components one at a time on ScienceWorld. Replacing the decoupled structure GP with a latent-space GP (\emph{w/o Structure GP}) drops NHV from 0.833 to 0.763, inflates tokens by 67.2\%, and caps peak quality at 0.924. Disabling runtime pruning (\emph{w/o Design Space Pruning}) reaches a comparable peak quality (0.926 vs.\ 0.938) but increases exploration cost. Across all three benchmarks (Table~\ref{tab:pruning-cost}), pruning cuts exploration time by 20.7\% and tokens by 16.1\% without reducing the best measured quality. Materialization reuse saves 6.6\% of the time and 6.7\% of the tokens, while dynamic Pareto early pruning saves 14.1\% and 9.4\%. Removing \emph{LLM Proposer} or \emph{Local Refinement} drops NHV to 0.802 and 0.773 and peak quality to 0.857 and 0.841.\looseness=-1

\textbf{Dynamic Selection Ablation.} In Figures~\ref{fig:sci-ablation}(b)--(c), \emph{w/o Dynamic Selection} drops peak quality from 0.938 to 0.918 and raises latency by 8.5\% (50.0\,s vs.\ 46.1\,s) at comparable token cost (58.6k vs.\ 58.4k). At the 95\% and 90\% targets on ScienceWorld (Table~\ref{tab:matched-quality-raw}), \emph{w/o Dynamic Selection} inflates tokens by 27.4\%--28.5\% and latency by 15.1\%--17.9\% compared with per-query plan selection at comparable quality. 
Figure~\ref{fig:routing-heatmap} shows how dynamic selection adapts plan structure and injection policy per task. In Figure~\ref{fig:routing-heatmap}(a), Electric Circuit favors task-level successful traces like Plan~A, Biology/Classify picks mixed success--failure retrieval like Plan~C to distinguish similar species, and Matter/Chemistry splits between task-level and step-level retrieval. In Figure~\ref{fig:routing-heatmap}(b), COAT uses fixed Top-$k$ injection on short episodes and token-budgeted injection on long episodes to bound context cost.\looseness=-1

\begin{figure}[!tbp]
\centering
\includegraphics[width=\columnwidth]{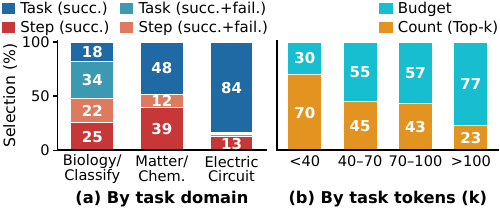}
\caption[Plan selection on ScienceWorld TEST]{{Dynamic plan selector choices on ScienceWorld TEST: (a)~retrieval plan group by task category, (b)~trajectory injection policy group by task tokens.}}
\label{fig:routing-heatmap}
\end{figure}

\begin{figure}[!tbp]
\centering
\begin{subfigure}[b]{0.46\columnwidth}
  \centering
  \includegraphics[width=\linewidth]{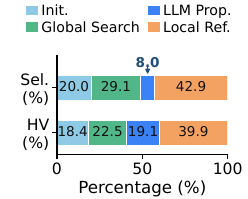}
  \caption{Per-channel attribution.}
  \label{fig:measured-channel-contribution}
\end{subfigure}\hfill
\begin{subfigure}[b]{0.46\columnwidth}
  \centering
  \includegraphics[width=\linewidth]{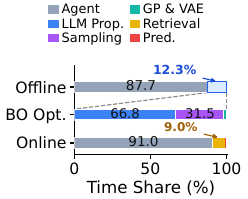}
  \caption{System time breakdown.}
  \label{fig:system-overhead}
\end{subfigure}
\caption{Average attribution and overhead across benchmarks: (a) selection (top) and HV (bottom) share; (b) offline total, BO (12.3\% zoom), and online time.}
\label{fig:attribution-and-overhead}
\end{figure}

\textbf{Per-Channel Contribution in Exploration.} Figure~\ref{fig:measured-channel-contribution} compares each channel's share of selected evaluations (\emph{Sel.}) and final hypervolume (\emph{HV}). \emph{Initialization} and \emph{Global Search} take 49.1\% of selections and 40.9\% of HV for broad coverage. \emph{LLM Proposer} wins only 8.0\% of evaluations yet contributes 19.1\% of HV, over twice its selection share. \emph{Local Refinement} leads with 42.9\% of selections and 39.9\% of HV by steadily tuning promising frontier plans.\looseness=-1

\begin{table}[!tbp]
\begingroup
\centering\footnotesize
\caption{Design space pruning over $B{=}50$ evaluations: offline time (h), executed tokens (M), and best TEST $Q$ (mean $\pm$ SE, 3 runs; Improvement: rel.\ \% for Time/Tokens, abs.\ $\Delta Q$).}
\label{tab:pruning-cost}
\renewcommand{\arraystretch}{0.94}
\setlength{\aboverulesep}{0.2ex}\setlength{\belowrulesep}{0.2ex}
\setlength{\tabcolsep}{2.4pt}
\resizebox{\columnwidth}{!}{%
\begin{tabular}{@{}ll rrr@{}}
\toprule
Benchmark & Method & Time (h)\,$\downarrow$ & Tokens (M)\,$\downarrow$ & Best $Q$\,$\uparrow$ \\
\midrule
ALFWorld & w/o Design Space Pruning & 20.61{\scriptsize$\pm$0.51} & 1494.8{\scriptsize$\pm$8.0} & 0.920{\scriptsize$\pm$0.013} \\
 & \textbf{COAT} & \textbf{17.69}{\scriptsize$\pm$0.72} & \textbf{1273.5}{\scriptsize$\pm$11.5} & \textbf{0.945}{{\scriptsize$\pm$0.007}} \\
 & \textbf{Improvement} & \textbf{$-$14.2\%} & \textbf{$-$14.8\%} & \textbf{$+$0.025} \\
\midrule
ScienceWorld & w/o Design Space Pruning & 18.41{\scriptsize$\pm$0.47} & 1122.6{\scriptsize$\pm$7.1} & 0.926{\scriptsize$\pm$0.035} \\
 & \textbf{COAT} & \textbf{15.82}{\scriptsize$\pm$0.61} & \textbf{998.3}{\scriptsize$\pm$3.4} & \textbf{0.938}{\scriptsize$\pm$0.026} \\
 & \textbf{Improvement} & \textbf{$-$14.1\%} & \textbf{$-$11.1\%} & \textbf{$+$0.012} \\
\midrule
WebShop & w/o Design Space Pruning & 22.29{\scriptsize$\pm$0.82} & 865.8{\scriptsize$\pm$13.8} & 0.510{\scriptsize$\pm$0.040} \\
 & \textbf{COAT} & \textbf{14.73}{\scriptsize$\pm$0.99} & \textbf{672.7}{\scriptsize$\pm$25.1} & \textbf{0.580}{\scriptsize$\pm$0.012} \\
 & \textbf{Improvement} & \textbf{$-$33.9\%} & \textbf{$-$22.3\%} & \textbf{$+$0.070} \\
\bottomrule
\end{tabular}}
\endgroup
\end{table}

\textbf{System Overhead.} Across Table~\ref{tab:pruning-cost}, 50-evaluation offline exploration takes 14.7--17.7\,hours per benchmark, with 87.7\% in agent execution and 12.3\% in COAT's optimizer (Figure~\ref{fig:system-overhead}): 8.2\% in LLM Proposer calls, 3.9\% in candidate sampling and decoding, and only 0.2\% in GP fitting and VAE inference. Online per-task latency is dominated by agent execution (91.0\%) and trajectory retrieval (9.0\%), while predictor scoring adds under 1\,ms per task (below 0.1\%).\looseness=-1

\subsection{Cross-Dataset Transfer}
\label{sec:exp-transfer}

Figure~\ref{fig:transfer-pareto} evaluates transferring frontier retrieval plans across all trajectory datasets. \emph{Zero-shot} deploys the source Pareto-frontier plans and selector on the target without plan exploration, while \emph{Transfer+20} reuses those plans, runs 20 extra retrieval plan explorations, and recalibrates the selector. Positive transfer occurs on WebShop$\to$ScienceWorld, WebShop$\to$ALFWorld, and ALFWorld$\to$ScienceWorld, where lightweight retrieval plans like WebShop's $k{=}3$ ColBERT setup or ALFWorld's 4-seed plans can limit the memory injection tax. Across these three transfers, \emph{Transfer+20} beats \emph{From scratch (20 evals)} by 14.6\%--39.2\% NHV, raising peak quality 0.5\%--12.3\% while cutting tokens 7.0\%--26.8\% and latency 3.2\%--21.4\%, and recovers up to 87.3\% and 78.5\% of \emph{COAT (50 evals)} NHV on ALFWorld and ScienceWorld. The reverse directions degrade performance: moving neural-reranker-free plans from ALFWorld or ScienceWorld into WebShop injects noisy traces into attribute-sensitive tasks, so \emph{Zero-shot} keeps only 13.5\%--27.5\% of \emph{COAT (50 evals)} NHV and \emph{Transfer+20} drops 10.4\%--14.2\% peak quality and 15.0\%--19.8\% NHV below \emph{From scratch (20 evals)}, while ScienceWorld$\to$ALFWorld sees a milder 1.1\% quality drop and 8.5\% higher latency despite 19.5\% fewer tokens.\looseness=-1

\begin{figure}[!tbp]
\centering
\includegraphics[width=\columnwidth]{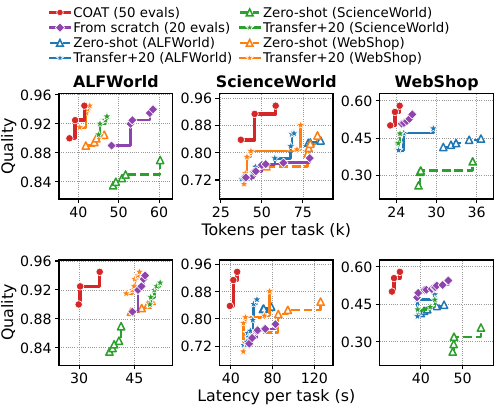}
\caption{Cross-dataset transfer on TEST tasks: Zero-shot and Transfer+20 vs.\ from-scratch COAT (20 and 50 evals).}
\label{fig:transfer-pareto}
\end{figure}

\subsection{Cross LLM-Agents Evaluation}
\label{sec:exp-backbone}

Table~\ref{tab:cross-backbone} evaluates COAT across Qwen3.8-27B, Claude Haiku 5.5, and GPT-5.6-Luna, running COAT's 50-evaluation exploration and dynamic selector calibration independently for each backbone LLM on each benchmark. Across all three LLMs and benchmarks, COAT raises quality while reducing steps, tokens (7.2\%--38.4\%), and latency (7.9\%--67.8\%). On ScienceWorld and WebShop, Claude Haiku 5.5 and GPT-5.6-Luna start from stronger NoMemory baselines, yielding smaller relative gains (15.0\%--73.9\% quality, 13.9\%--18.1\% fewer steps) than Qwen3.8-27B (45.2\%--408.8\% quality, 25.3\%--40.1\% fewer steps). On ALFWorld, where all three models share similar NoMemory quality (0.680--0.715), COAT delivers consistent gains: 33.6\%--39.7\% higher quality, 47.1\%--47.2\% fewer steps, 16.1\%--38.4\% fewer tokens, and 46.6\%--67.8\% lower latency.\looseness=-1

\begin{table}[!tbp]
\caption{COAT vs.\ NoMemory (NM) by LLM (3-seed means): tokens (Tok,~k), latency (Lat,~s), and steps (Stp) per task.}
\label{tab:cross-backbone}
\centering
\scriptsize
\setlength{\tabcolsep}{1.5pt}
\renewcommand{\arraystretch}{0.91}
\setlength{\aboverulesep}{0.28ex}\setlength{\belowrulesep}{0.28ex}
\noindent\resizebox{\columnwidth}{!}{%
\begin{tabular}{@{}ll@{\hspace{4pt}}rrrr@{\hspace{5pt}}rrrr@{\hspace{5pt}}rrrr@{}}
\toprule
 & & \multicolumn{4}{c}{ALFWorld} & \multicolumn{4}{c}{ScienceWorld} & \multicolumn{4}{c}{WebShop} \\
\cmidrule(lr){3-6}\cmidrule(lr){7-10}\cmidrule(lr){11-14}
LLM & Plan & $Q\uparrow$ & Tok$\downarrow$ & Lat$\downarrow$ & Stp$\downarrow$ & $Q\uparrow$ & Tok$\downarrow$ & Lat$\downarrow$ & Stp$\downarrow$ & $Q\uparrow$ & Tok$\downarrow$ & Lat$\downarrow$ & Stp$\downarrow$ \\
\midrule
\multirow{2}{*}{\shortstack[l]{Qwen3.8\\[-1pt]-27B}} & NM & .692 & 66.6 & 66.7 & 19.1 & .646 & 87.2 & 61.9 & 22.2 & .114 & 29.9 & 50.7 & 9.5 \\
 & COAT & \textbf{.945} & \textbf{41.5} & \textbf{35.6} & \textbf{10.1} & \textbf{.938} & \textbf{58.4} & \textbf{46.1} & \textbf{13.3} & \textbf{.580} & \textbf{24.5} & \textbf{35.0} & \textbf{7.1} \\
\midrule
\multirow{2}{*}{\shortstack[l]{Claude Haiku\\[-1pt]5.5}} & NM & .680 & 74.3 & 21.6 & 20.4 & .814 & 88.8 & 23.6 & 22.1 & .357 & 45.1 & 13.6 & 8.6 \\
 & COAT & \textbf{.950} & \textbf{45.8} & \textbf{9.5} & \textbf{10.8} & \textbf{.936} & \textbf{82.4} & \textbf{18.6} & \textbf{18.1} & \textbf{.621} & \textbf{38.9} & \textbf{9.4} & \textbf{7.3} \\
\midrule
\multirow{2}{*}{\shortstack[l]{GPT-5.6\\[-1pt]-Luna}} & NM & .715 & 24.9 & 23.6 & 21.2 & .758 & 28.4 & 22.9 & 20.3 & .549 & 13.8 & 52.7 & 7.2 \\
 & COAT & \textbf{.955} & \textbf{20.9} & \textbf{7.6} & \textbf{11.2} & \textbf{.939} & \textbf{23.5} & \textbf{21.1} & \textbf{16.9} & \textbf{.784} & \textbf{12.3} & \textbf{46.8} & \textbf{6.2} \\
\bottomrule
\end{tabular}}
\end{table}
\section{Related Work}
\label{sec:related-work}

\paragraph{Agent Experience Memory and Trajectory Stores.}
Agents reuse trajectories via fixed flat~\cite{zhao2024expel,fang2025memp} or graph and hierarchical memories~\cite{xu2025amem,zhang2025gmemory,jin2026exg}. ExpHarness~\cite{feng2026expharness} picks from a small single-objective policy set. M$^\star$~\cite{pan2026mstar} and ALMA~\cite{xiong2026alma} evolve task-level memory systems via LLM code search. MemEvolve~\cite{zhang2026memevolve} selects parent architectures by Pareto rank over task performance, cost, and latency, breaking ties by performance. For {query-level runtime} memory adaptation, recent controllers select among preset budget tiers, memory types, or experience formats~\cite{zhang2026budgetmem,zhu2026tiermem,zhang2026rfmem,wen2026memotype,zhao2026omce,jiang2026memcon}, and query-conditioned compilers rewrite or disclose retrieved evidence through extra serving-time LLM calls~\cite{li2026memcompile,fu2026apdmem}. Other works~\cite{zheng2026trajectorydb,liao2026expgraphs,bae2026akasicmem,duan2026plasmod} unify multi-storage state governance but omit multi-objective retrieval optimization.
TriviumDB~\cite{xiao2026triviumdb} uses a bounded Cascades
optimizer to select physical operators for a given hybrid query.

\paragraph{RAG and Semantic Query Optimization.}
RAG optimizers~\cite{conway2025syftr,zhang2026ragstack,strand2026agenticautorag,kartal2025ragsmith,liang2025athena} search fixed templates or deploy one static pipeline. Adaptive-RAG~\cite{jeong2024adaptiverag}, METIS~\cite{ray2025metis}, and Retriever Portfolios~\cite{stouras2026portfolios} adapt depth or route over fixed or finite candidate pools. Semantic engines optimize table operators via cascades~\cite{patel2024lotus}, bandits and Cascades~\cite{liu2025palimpzest,russo2025abacus}, agentic rewrites~\cite{shankar2025docetl,wei2026moar}, reordering~\cite{sun2025quest}, adaptive execution~\cite{qi2026sema}, or prompts~\cite{khattab2024dspy}.

\paragraph{Bayesian Optimization and Database Query Optimization.}
Grammar VAEs~\cite{kusner2017grammar} and BO SQL planners~\cite{tao2025bayesqo,pan2026obelisk} target single-objective or fixed-semantics plans. Classical, multi-objective, and learned query optimizers~\cite{selinger1979access,graefe1995cascades,trummer2014moqo,marcus2021bao,doshi2023kepler} and DBMS tuners~\cite{vanaken2017ottertune,zhang2024protox,chen2025aqetuner} tune equivalent SQL plans or knobs.

\section{Limitations and Future Work}
\label{sec:limitations}
\label{sec:future-work}

{\textbf{(1)~Adaptive retrieval triggering and prefix caching.} COAT retrieves once at task entry and cannot refresh memory as task state drifts across long episodes~\cite{zhang2026adamem}. Jointly deciding when to retrieve and which plan to run addresses this drift, while unconditional per-step re-retrieval can hurt accuracy~\cite{ferraz2026exprag} and increase retrieval cost and KV-cache invalidation.\looseness=-1\par}

\textbf{(2)~Evolving stores and tiered compaction.} COAT assumes a static, uncompressed store offline, whereas production stores ingest and evict traces continuously under multi-tenant and privacy limits~\cite{zheng2026trajectorydb}. Timestamp and policy-version columns enable validity pushdown~\cite{fan2026dejavubench} alongside incremental policy--store updates~\cite{ye2026coevomem}.\looseness=-1

{\textbf{(3)~Hybrid cost models and cross-backbone adaptation.} COAT relies on black-box profiling for one backbone LLM, leaving backbone-specific re-optimization and large-scale storage latency from index scans, graph traversals, and joins~\cite{zheng2026trajectorydb,liao2026expgraphs} unmodeled, which motivates hybrid analytical--surrogate models.\looseness=-1\par}

\textbf{(4)~Agent-owned retrieval optimization.} Recent agentic memory systems expose memory operations as tools or train retrieval policies via reinforcement learning~\cite{packer2023memgpt,yan2025memoryr1,yu2026agemem,zhang2026memrl}, yet assume fixed backends and optimize accuracy alone. Exposing parameterized retrieval plans as callable tools lets an agent use COAT's trained Pareto frontier as a reward signal to adapt trajectory retrieval across quality, token, and latency budgets online.\looseness=-1
\section{Conclusion}
\label{sec:conclusion}

We presented \textbf{COAT}, a multi-objective optimizer for trajectory retrieval over vector--graph--relational stores that jointly explores plan structures and configurations with per-query runtime adaptation. Across ALFWorld, ScienceWorld, and WebShop, COAT outperforms all memory baselines, raising quality to $1.37\times$--$5.09\times$ over \emph{NoMemory} while cutting tokens up to 64.2\% and latency up to 60.3\% over memory baselines. Under the same budget, COAT achieves up to 113.6\% higher normalized hypervolume than search baselines and leads across all evaluated quality targets.\looseness=-1

\clearpage
\bibliographystyle{ACM-Reference-Format}
\bibliography{refs}
\clearpage
\appendix
\section{GP Surrogate Kernel Accuracy}
\label{app:gp-kernel-accuracy}

Table~\ref{tab:gp-kernel-accuracy} compares GP surrogate prediction accuracy across 773 evaluated plans from all three benchmarks, contrasting a latent-space kernel on VAE vectors $z$ against COAT's MinMax Tanimoto structure kernel on decoded plan features $\psi(p)$. Moving the surrogate to $\psi(p)$ reduces MAPE from 15.5\% to 8.0\% on quality, from 28.7\% to 6.2\% on tokens, and from 12.4\% to 8.9\% on latency, while raising Spearman rank correlation $\rho_s$ from 0.37 to 0.61 on quality, from 0.50 to 0.87 on tokens, and from 0.50 to 0.75 on latency.

\begin{table}[!htbp]
\caption{Gaussian Process (GP) surrogate kernel accuracy: latent-space vs.\ COAT's structure kernel ($n$: evaluated plans across all benchmarks; MAPE (\%) and Spearman $\rho_s$).}
\label{tab:gp-kernel-accuracy}
\centering\scriptsize
\setlength{\tabcolsep}{3pt}
\resizebox{\columnwidth}{!}{%
\begin{tabular}{@{}l r cc cc cc@{}}
\toprule
 & & \multicolumn{2}{c}{Quality} & \multicolumn{2}{c}{Tokens} & \multicolumn{2}{c}{Latency} \\
\cmidrule(lr){3-4}\cmidrule(lr){5-6}\cmidrule(lr){7-8}
Kernel & $n$ & MAPE(\%) & $\rho_s$ & MAPE(\%) & $\rho_s$ & MAPE(\%) & $\rho_s$ \\
\midrule
Latent Space Kernel & 773 & 15.5 & 0.37 & 28.7 & 0.50 & 12.4 & 0.50 \\
Structure Kernel (COAT) & 773 & \textbf{8.0} & \textbf{0.61} & \textbf{6.2} & \textbf{0.87} & \textbf{8.9} & \textbf{0.75} \\
\bottomrule
\end{tabular}}
\end{table}
\FloatBarrier

\section{VAE vs.\ LLM and Discrete Search}
\label{app:llm-decoder}
\label{app:vae-vs-discrete}

To evaluate the role of COAT's VAE, we compare COAT against three VAE-free candidate generators that start from the same initial plans and keep the rest of the optimizer unchanged. First, we replace the VAE encoder and decoder with an LLM generator using local Qwen3.8 or Claude Sonnet, serializing the plan grammar, Pareto-frontier retrieval plans, and recent profiling outcomes into a JSON prompt to generate global plans and variations before GP scoring. Second, we build a \emph{w/o VAE} discrete search variant that removes the VAE encoder, decoder, and pCN walks, replacing them with discrete local mutation on the query plan tree. At each search step, the discrete variant applies one to four grammar-valid edits covering parameter changes, implementation swaps, operator insertions or deletions, adjacent operator reorders, and branch rewrites across 1,000 proposals per round.

Figure~\ref{fig:llm-decoder-ablation} and Table~\ref{tab:llm-decoder-ablation} compare NHV and exploration tokens over 50 evaluations alongside quality, tokens, and latency at each method's highest-quality operating point. COAT reaches 0.833 DEV NHV with 998.3M exploration tokens, ahead of Qwen3.8 at 0.778, Claude Sonnet at 0.752, and \emph{w/o VAE} at 0.751. COAT reaches the highest peak quality at 0.938 with 58.4k tokens and 46.1\,s, outperforming Claude Sonnet at 0.898, \emph{w/o VAE} at 0.873, and Qwen3.8 at 0.865 while cutting tokens by 21.7\% to 34.6\%. LLM generators take 2.29 to 3.73\,s per plan and lose candidates to syntax errors. Discrete local mutation runs fast at 2.2\,ms per plan with 100\% syntax validity and real-time GP guidance, yet COAT still leads it by 10.9\% in DEV NHV and 7.4\% in TEST peak quality while cutting TEST tokens by 34.6\%, because unaligned discrete edits navigate coupled structure and parameter changes less smoothly than pCN walks over COAT's latent space.

\begin{figure}[!htbp]
\centering
\includegraphics[width=\columnwidth]{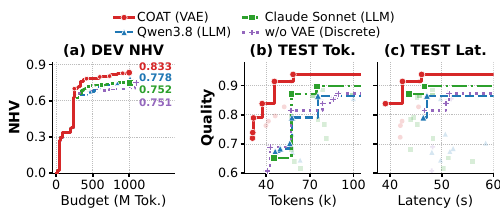}
\caption{COAT (VAE) vs.\ Qwen3.8, Claude Sonnet, and w/o VAE discrete local mutation on ScienceWorld: (a)~DEV NHV vs.\ exploration tokens, and (b, c)~TEST Pareto frontiers.}
\label{fig:llm-decoder-ablation}
\end{figure}

\begin{table}[!htbp]
\centering\scriptsize
\caption{ScienceWorld VAE ablation over 50 evaluations, comparing offline DEV NHV and exploration tokens, held-out TEST quality, tokens, and latency at each method's highest-quality operating point.}
\label{tab:llm-decoder-ablation}
\label{tab:vae-vs-discrete-ablation}
\setlength{\tabcolsep}{2.2pt}
\resizebox{\columnwidth}{!}{%
\begin{tabular}{@{}l r r r r r r r@{}}
\toprule
 & \multicolumn{2}{c}{DEV Search} & \multicolumn{3}{c}{TEST Peak-Quality Point} & \multicolumn{2}{c}{Generation} \\
\cmidrule(lr){2-3}\cmidrule(lr){4-6}\cmidrule(lr){7-8}
Generator & NHV$\uparrow$ & Tok.\,(M)$\downarrow$ & Peak $Q\uparrow$ & Tok.\,(k)$\downarrow$ & Lat.\,(s)$\downarrow$ & Time$\downarrow$ & Valid$\uparrow$ \\
\midrule
Claude Sonnet & 0.752 & 1,012.5 & 0.898 & 74.6 & 46.6 & 2.29\,s & 95.6\% \\
Qwen3.8 & 0.778 & 1,010.6 & 0.865 & 75.5 & 47.1 & 3.73\,s & 98.4\% \\
w/o VAE (Discrete) & 0.751 & 1,094.7 & 0.873 & 89.3 & 51.4 & 2.2\,ms & \textbf{100.0\%} \\
\textbf{COAT (VAE)} & \textbf{0.833} & \textbf{998.3} & \textbf{0.938} & \textbf{58.4} & \textbf{46.1} & \textbf{$<$1\,ms} & \textbf{100.0\%} \\
\bottomrule
\end{tabular}}
\end{table}
\FloatBarrier

\newpage
\section{End-to-End Baseline Comparison Results}
\label{app:memory-results}

\begin{table}[!htbp]
\begingroup\centering\footnotesize
\caption{{Figure~\ref{fig:memory-operator-ladder}} on ALF/Sci/Web (Tok.\ in k, Lat.\ in s, St.\ = avg.\ steps; mean $\pm$ SE across 3 runs; bold = best).}
\label{tab:memory-system-summary}
\renewcommand{\arraystretch}{0.92}
\setlength{\aboverulesep}{0.25ex}\setlength{\belowrulesep}{0.25ex}
\setlength{\tabcolsep}{1.5pt}
\newcommand{\mse}[2]{\begin{tabular}[c]{@{}r@{}}#1\\[-1.5pt]{\scriptsize$\pm$#2}\end{tabular}}
\noindent\resizebox{\columnwidth}{!}{\begin{tabular}{@{}l@{\hspace{4pt}}rrrr@{\hspace{5pt}}rrrr@{\hspace{5pt}}rrrr@{}}
\toprule
 & \multicolumn{4}{c}{ALF} & \multicolumn{4}{c}{Sci} & \multicolumn{4}{c}{Web} \\
\cmidrule(lr){2-5}\cmidrule(lr){6-9}\cmidrule(lr){10-13}
System & $Q\uparrow$ & Tok.$\downarrow$ & Lat.$\downarrow$ & {St.$\downarrow$} & $Q\uparrow$ & Tok.$\downarrow$ & Lat.$\downarrow$ & {St.$\downarrow$} & $Q\uparrow$ & Tok.$\downarrow$ & Lat.$\downarrow$ & {St.$\downarrow$} \\
\midrule
NoMemory & \mse{0.692}{0.010} & \mse{66.6}{1.0} & \mse{66.7}{0.7} & \mse{19.1}{0.2} & \mse{0.646}{0.016} & \mse{87.2}{0.1} & \mse{61.9}{0.3} & \mse{22.2}{0.1} & \mse{0.114}{0.015} & \mse{29.9}{0.2} & \mse{50.7}{0.4} & \mse{9.5}{0.1} \\[1.8pt]
Mem\textsuperscript{p} & \mse{0.823}{0.008} & \mse{44.7}{0.5} & \mse{46.2}{0.2} & \mse{14.7}{0.1} & \mse{0.728}{0.021} & \mse{85.0}{0.9} & \mse{69.0}{0.5} & \mse{20.4}{0.1} & \mse{0.325}{0.016} & \mse{44.7}{0.6} & \mse{44.2}{0.3} & \mse{8.5}{0.1} \\[1.8pt]
ExpeL & \mse{0.873}{0.017} & \mse{48.3}{2.7} & \mse{53.7}{2.2} & \mse{12.1}{0.5} & \mse{0.807}{0.019} & \mse{80.8}{2.3} & \mse{72.4}{2.6} & \mse{18.3}{0.5} & \mse{0.251}{0.019} & \mse{39.2}{1.1} & \mse{59.1}{2.4} & \mse{9.7}{0.2} \\[1.8pt]
A-MEM & \mse{0.902}{0.014} & \mse{49.2}{2.9} & \mse{56.9}{2.4} & \mse{11.8}{0.5} & \mse{0.817}{0.017} & \mse{89.6}{2.4} & \mse{81.1}{2.9} & \mse{18.7}{0.5} & \mse{0.366}{0.022} & \mse{41.8}{1.1} & \mse{58.4}{2.3} & \mse{9.2}{0.2} \\[1.8pt]
ExpHarness & \mse{0.888}{0.007} & \mse{46.5}{0.7} & \mse{44.7}{0.8} & \mse{12.5}{0.6} & \mse{0.791}{0.014} & \mse{64.0}{0.3} & \mse{56.4}{0.7} & \mse{18.8}{0.1} & \mse{0.377}{0.013} & \mse{32.5}{2.3} & \mse{48.3}{0.8} & \mse{8.2}{0.2} \\[1.8pt]
EXG & \mse{0.883}{0.007} & \mse{42.4}{0.5} & \mse{41.5}{0.5} & \mse{11.6}{0.6} & \mse{0.874}{0.025} & \mse{86.0}{0.5} & {\mse{65.8}{2.8}} & \mse{18.1}{0.1} & \mse{0.452}{0.009} & \mse{32.9}{2.0} & \mse{46.5}{0.8} & \mse{7.7}{0.1} \\[1.8pt]
G-Memory & \mse{0.893}{0.015} & \mse{49.8}{3.0} & \mse{57.9}{2.3} & \mse{12.4}{0.6} & \mse{0.869}{0.021} & \mse{143.7}{5.4} & \mse{110.4}{4.7} & \mse{19.8}{0.2} & \mse{0.467}{0.023} & \mse{68.5}{1.6} & \mse{88.1}{3.5} & \mse{8.8}{0.2} \\
\midrule
\textbf{COAT} & \mse{\textbf{0.945}}{0.007} & \mse{\textbf{41.5}}{0.6} & \mse{\textbf{35.6}}{0.7} & \mse{\textbf{10.1}}{0.5} & \mse{\textbf{0.938}}{0.026} & \mse{\textbf{58.4}}{2.9} & \mse{\textbf{46.1}}{1.7} & \mse{\textbf{13.3}}{0.5} & \mse{\textbf{0.580}}{0.012} & \mse{\textbf{24.5}}{0.3} & \mse{\textbf{35.0}}{0.3} & \mse{\textbf{7.1}}{0.2} \\
\midrule
\emph{vs.\ NoMem.\ (\%)} & $+$36.6 & $-$37.7 & $-$46.6 & {$-$47.1} & $+$45.2 & $-$33.0 & $-$25.5 & {$-$40.1} & $+$408.8 & $-$18.1 & $-$31.0 & {$-$25.3} \\
\bottomrule
\end{tabular}}
\par\endgroup
\end{table}
\FloatBarrier

\clearpage
\section{Hyperparameter Sensitivity Analysis}
\label{app:hyperparam-sensitivity}

\begin{table}[!htbp]
\centering\scriptsize
\caption{Sensitivity study of near-frontier relaxation parameter $(\varepsilon_Q, \varepsilon_C)$ at the peak-quality operating point under $w_T{=}w_L{=}0.50$, reporting post-pruning retrieval plan size $|C|$ from $B{=}50$ exploration, TEST quality $Q$, tokens $T$, and latency $L$. Best values per benchmark are in bold, and $\dagger$ marks COAT defaults.}
\label{tab:phase3-relaxation}
\setlength{\tabcolsep}{3.8pt}
\renewcommand{\arraystretch}{0.92}
\resizebox{\columnwidth}{!}{%
\begin{tabular}{@{}l l r r r r@{}}
\toprule
Benchmark & $(\varepsilon_Q, \varepsilon_C)$ & $|C|$ & $Q\uparrow$ & $T\downarrow$ & $L\downarrow$ \\
\midrule
\multirow{6}{*}{ALFWorld}
 & $(0, 0)$ & 6 & 0.925 & 42.4k & 44.4s \\
 & $(0.01, 0.10)$ & 14 & 0.920 & 44.5k & 47.1s \\
 & $(0.02, 0.10)$ & 16 & 0.930 & \textbf{40.8k} & 38.4s \\
 & $(0.02, 0.25)^\dagger$ & 25 & \textbf{0.945} & 41.5k & \textbf{35.6s} \\
 & $(0.05, 0.50)$ & 36 & 0.930 & 40.9k & 43.4s \\
 & $(\infty, \infty)$ & 42 & 0.932 & 45.9k & 40.4s \\
\midrule
\multirow{6}{*}{ScienceWorld}
 & $(0, 0)$ & 4 & 0.928 & \textbf{49.7k} & 47.0s \\
 & $(0.01, 0.10)$ & 7 & 0.923 & 55.5k & 48.3s \\
 & $(0.02, 0.10)$ & 10 & 0.920 & 55.9k & 48.3s \\
 & $(0.02, 0.25)^\dagger$ & 12 & \textbf{0.938} & 58.4k & \textbf{46.1s} \\
 & $(0.05, 0.50)$ & 28 & 0.920 & {54.2k} & 48.0s \\
 & $(\infty, \infty)$ & 41 & 0.918 & 58.7k & 50.7s \\
\midrule
\multirow{6}{*}{WebShop}
 & $(0, 0)$ & 4 & 0.564 & 25.4k & 46.6s \\
 & $(0.01, 0.10)$ & 4 & 0.564 & 25.4k & 46.6s \\
 & $(0.02, 0.10)$ & 4 & 0.564 & 25.4k & 46.6s \\
 & $(0.02, 0.25)^\dagger$ & 6 & 0.580 & \textbf{24.5k} & \textbf{35.0s} \\
 & $(0.05, 0.50)$ & 11 & 0.537 & 27.5k & 35.2s \\
 & $(\infty, \infty)$ & 44 & \textbf{0.590} & 27.3k & 35.2s \\
\bottomrule
\end{tabular}}
\end{table}

\begin{table}[!htbp]
\centering\scriptsize
\caption{Sensitivity study of cost weights $(w_T, w_L)$ at the peak-quality operating point under default $(\varepsilon_Q, \varepsilon_C){=}(0.02, 0.25)$. Best values per benchmark are in bold, and $\dagger$ marks COAT defaults.}
\label{tab:phase3-weights}
\setlength{\tabcolsep}{4.5pt}
\renewcommand{\arraystretch}{0.95}
\resizebox{\columnwidth}{!}{%
\begin{tabular}{@{}l l r r r@{}}
\toprule
Benchmark & $(w_T, w_L)$ & $Q\uparrow$ & $T\downarrow$ & $L\downarrow$ \\
\midrule
\multirow{5}{*}{ALFWorld}
 & $(1.00, 0.00)$ & 0.925 & \textbf{41.0k} & 39.2s \\
 & $(0.75, 0.25)$ & 0.925 & \textbf{41.0k} & 39.2s \\
 & $(0.50, 0.50)^\dagger$ & \textbf{0.945} & {41.5k} & 35.6s \\
 & $(0.25, 0.75)$ & 0.925 & 42.8k & 36.1s \\
 & $(0.00, 1.00)$ & 0.920 & 43.0k & \textbf{34.7s} \\
\midrule
\multirow{5}{*}{ScienceWorld}
 & $(1.00, 0.00)$ & 0.920 & \textbf{52.8k} & 46.3s \\
 & $(0.75, 0.25)$ & 0.918 & 55.9k & 45.1s \\
 & $(0.50, 0.50)^\dagger$ & \textbf{0.938} & 58.4k & 46.1s \\
 & $(0.25, 0.75)$ & 0.924 & 58.9k & {44.1s} \\
 & $(0.00, 1.00)$ & 0.928 & 59.0k & \textbf{43.8s} \\
\midrule
\multirow{5}{*}{WebShop}
 & $(1.00, 0.00)$ & 0.575 & \textbf{23.6k} & 35.4s \\
 & $(0.75, 0.25)$ & 0.568 & 23.7k & 34.3s \\
 & $(0.50, 0.50)^\dagger$ & \textbf{0.580} & {24.5k} & 35.0s \\
 & $(0.25, 0.75)$ & 0.579 & 29.7k & 34.4s \\
 & $(0.00, 1.00)$ & 0.570 & 33.0k & \textbf{33.6s} \\
\bottomrule
\end{tabular}}
\end{table}
\FloatBarrier

\section{Cross-Dataset Transfer Summary}
\label{app:cross-dataset-transfer}

Table~\ref{tab:transfer-summary} reports TEST normalized hypervolume, recovery relative to 50-evaluation COAT, relative NHV change against 20-evaluation from-scratch search, and peak-quality operating points across all six source--target pairs in Figure~\ref{fig:transfer-pareto}.

\begin{table}[!htbp]
\centering\scriptsize
\caption{Complete cross-dataset transfer results across all six source--target pairs on held-out TEST tasks under per-benchmark $[0,1]^3$ normalization bounds enclosing all evaluated TEST frontiers, comparing Zero-shot (ZS) and Transfer+20 (T+20) against 20-evaluation from-scratch search. We report normalized hypervolume (NHV), share of 50-evaluation COAT NHV (\%\,C50), relative NHV change vs.\ 20-evaluation from-scratch search ($\Delta$\,S20), and peak quality $Q$ with its tokens $T$ and latency $L$.}
\label{tab:transfer-summary}
\setlength{\tabcolsep}{2.4pt}
\renewcommand{\arraystretch}{0.92}
\resizebox{\columnwidth}{!}{%
\begin{tabular}{@{}l r r r r r r@{}}
\toprule
Target / Method & NHV$\uparrow$ & \%\,C50 & $\Delta$\,S20 & Peak $Q\uparrow$ & $T$\,(k)$\downarrow$ & $L$\,(s)$\downarrow$ \\
\midrule
\multicolumn{7}{@{}l}{\textbf{Target: ALFWorld}} \\
From scratch (20) & 0.649 & 76.2\% & 0.0\% & 0.940 & 58.5 & 47.9 \\
Web $\to$ ALF (ZS) & 0.629 & 73.9\% & $-$3.0\% & 0.905 & 46.4 & 49.6 \\
Web $\to$ ALF (T+20) & 0.743 & 87.3\% & +14.6\% & 0.945 & 42.8 & 46.4 \\
Sci $\to$ ALF (ZS) & 0.525 & 61.7\% & $-$19.0\% & 0.870 & 60.3 & 41.4 \\
Sci $\to$ ALF (T+20) & 0.645 & 75.8\% & $-$0.6\% & 0.930 & 47.1 & 52.0 \\
\midrule
\multicolumn{7}{@{}l}{\textbf{Target: ScienceWorld}} \\
From scratch (20) & 0.487 & 56.4\% & 0.0\% & 0.784 & 79.1 & 82.8 \\
Web $\to$ Sci (ZS) & 0.542 & 62.8\% & +11.4\% & 0.851 & 83.8 & 126.0 \\
Web $\to$ Sci (T+20) & 0.678 & 78.5\% & +39.2\% & 0.881 & 73.6 & 77.2 \\
ALF $\to$ Sci (ZS) & 0.443 & 51.3\% & $-$9.1\% & 0.836 & 85.8 & 78.6 \\
ALF $\to$ Sci (T+20) & 0.637 & 73.8\% & +30.9\% & 0.857 & 69.6 & 65.0 \\
\midrule
\multicolumn{7}{@{}l}{\textbf{Target: WebShop}} \\
From scratch (20) & 0.367 & 67.8\% & 0.0\% & 0.545 & 26.4 & 46.6 \\
ALF $\to$ Web (ZS) & 0.149 & 27.5\% & $-$59.5\% & 0.448 & 36.7 & 45.5 \\
ALF $\to$ Web (T+20) & 0.312 & 57.6\% & $-$15.0\% & 0.489 & 29.5 & 43.3 \\
Sci $\to$ Web (ZS) & 0.073 & 13.5\% & $-$80.1\% & 0.357 & 35.4 & 54.4 \\
Sci $\to$ Web (T+20) & 0.295 & 54.4\% & $-$19.8\% & 0.468 & 24.6 & 43.3 \\
\bottomrule
\end{tabular}}
\end{table}
\FloatBarrier
\end{document}